\documentclass[12pt,letterpaper]{article}
\ifdefined\pdfminorversion\pdfminorversion=7\fi

\newif\ifAnonymous
\Anonymousfalse

\usepackage[margin=1in]{geometry}
\usepackage[T1]{fontenc}
\usepackage[utf8]{inputenc}
\usepackage{newpxtext}
\usepackage{ragged2e, amsthm}

\usepackage{mathtools}
\mathtoolsset{showonlyrefs}
\usepackage{newpxmath}
\usepackage{booktabs}
\usepackage{enumitem}
\usepackage{microtype}
\usepackage{bm}
\usepackage[authoryear,round]{natbib}
\bibpunct{(}{)}{;}{a}{}{,}
\usepackage[dvipsnames]{xcolor}
\usepackage{tabularx}
\usepackage{graphicx}
\usepackage{caption}
\usepackage{float}
\makeatletter
\g@addto@macro\fs@ruled{%
  \def\@fs@pre{{\color{black}\hrule height.8pt depth0pt}\kern2pt}%
  \def\@fs@mid{\kern2pt{\color{black}\hrule}\kern2pt}%
  \def\@fs@post{\kern2pt{\color{black}\hrule}\relax}%
}
\makeatother
\usepackage{placeins}
\usepackage{pdflscape}

\usepackage{setspace}
\usepackage{titlesec}
\titleformat{\section}{\normalfont\Large\bfseries}{\thesection.}{1em}{}
\usepackage{titletoc}

\usepackage{afterpage}

\graphicspath{{Plots/}}

\floatstyle{ruled}
\newfloat{algorithm}{tbp}{loa}
\floatname{algorithm}{Algorithm}

\usepackage[
  colorlinks = true,
  linkcolor = blue,
  citecolor = blue,
  urlcolor = blue
]{hyperref}

\usepackage{siunitx}

\let\oldeqref\eqref
\renewcommand{\eqref}[1]{%
  \begingroup
  \hypersetup{linkcolor=red}%
  \oldeqref{#1}%
  \endgroup
}

\usepackage{doi}

\usepackage{orcidlink}

\usepackage{fancyhdr}
\usepackage{lastpage}


\newcommand{\mainsecref}[1]{\hyperref[#1]{Section~\ref*{#1}}}
\newcommand{\mainfigref}[1]{\hyperref[#1]{Figure~\ref*{#1}}}
\newcommand{\maintabref}[1]{\hyperref[#1]{Table~\ref*{#1}}}
\newcommand{\mainalgref}[1]{\hyperref[#1]{Algorithm~\ref*{#1}}}

\newcommand{\appref}[1]{\hyperref[#1]{Appendix~\ref*{#1}}}
\newcommand{\apptabref}[1]{\hyperref[#1]{Appendix Table~\ref*{#1}}}
\newcommand{\appfigref}[1]{\hyperref[#1]{Appendix Figure~\ref*{#1}}}
\newcommand{\appalgref}[1]{\hyperref[#1]{Algorithm~\ref*{#1}}}

\newcommand{\suppsecref}[1]{\hyperref[#1]{Section~\ref*{#1}}}
\newcommand{\supptabref}[1]{\hyperref[#1]{Table~\ref*{#1}}}
\newcommand{\suppfigref}[1]{\hyperref[#1]{Figure~\ref*{#1}}}
\newcommand{\suppalgref}[1]{\hyperref[#1]{Algorithm~\ref*{#1}}}
\newcommand{\suppeqref}[1]{\hyperref[#1]{Equation~\ref*{#1}}}

\newcommand{\supportingref}[1]{\hyperref[#1]{Supporting Information} (\hyperref[#1]{Section~\ref*{#1}})}

\newcommand{\E}{\mathbb{E}}
\newcommand{\Var}{\mathrm{Var}}

\newcommand{\Normal}{\mathcal{N}}

\newcommand{\ManuscriptTitle}{Reference-based multiple imputation for recurrent events with a dependent terminal event}

\newcommand{\AuthorBlock}{
\ifAnonymous
Author details withheld for anonymous review.
\else
Divan Aristo Burger\,\orcidlink{0000-0001-8096-6371}$^{1, 2, *}$
\fi
}

\newcommand{\AffiliationBlock}{
\ifAnonymous

\else
\begin{tabularx}{\textwidth}{@{}r@{\hspace{0.4em}}X@{}}
$^{1}$ & Cytel Inc., Waltham, MA, USA\\
$^{2}$ & Department of Mathematical Statistics and Actuarial Science, University of the Free State, Bloemfontein, South Africa
\end{tabularx}
\fi
}

\newcommand{\CorrespondingAuthor}{
\ifAnonymous

\else
\begin{tabularx}{\textwidth}{@{}r@{\hspace{0.4em}}X@{}}
$^{*}$ & Corresponding author: Divan A. Burger, Cytel Inc., 1050 Winter Street, Waltham, MA 02451, USA. Email: \href{mailto:divanaburger@gmail.com}{\texttt{divanaburger@gmail.com}}
\end{tabularx}
\fi
}

\newcommand{\MainAbstractText}{%
Recurrent event burden depends on event frequency and survival. When observation of recurrence and vital status ends before the analysis horizon while a participant is alive, sensitivity analysis must address both processes. We develop reference-based multiple imputation using piecewise constant recurrence intensities and mortality hazards linked through shared Gaussian log frailty. Separate borrowing weights retain, attenuate, or remove conditional treatment effects after censoring. Imputation preserves observed histories and uses joint posterior draws of parameters and participant frailties. Each imputation completes survival first, then generates recurrent counts before death or the analysis horizon. Completed datasets provide contrasts in cumulative counts, death risk, and restricted mean survival, with inference using Rubin's rules. Separate simulations assess parameter recovery and inference after imputation. Under matched generating and imputation assumptions, treatment contrasts had small bias. Continuation of assigned treatment effects gave coverage broadly close to nominal; removing both effects after censoring produced conservative coverage. An application to hospitalization and mortality in a public heart failure trial subset illustrates how mortality borrowing can offset increases in recurrent counts by shortening survival. The framework makes assumptions about both unobserved processes explicit and supports interpretation of recurrent event burden alongside survival.
}

\newcommand{\KeywordBlock}{%
\noindent\textbf{Key words:}\enspace Joint frailty model; Missing not at random; Sensitivity analysis\par
}

\newcommand{\MainTitlePageContent}{
\noindent\textbf{Abstract}

\vspace{0.25cm}

\noindent\ignorespaces\MainAbstractText

\vspace{0.5cm}

\KeywordBlock
}

\newcommand{\MakeManuscriptTitlePage}[2]{
\begin{titlepage}
\thispagestyle{empty}

{\Large\bfseries #1\par}

\vspace{0.5cm}

\rule{\textwidth}{0.4pt}

\vspace{0.6cm}

{\large \AuthorBlock\par}

\vspace{0.55cm}

\begin{minipage}{\textwidth}
{\small \AffiliationBlock\par}
\end{minipage}

\vspace{0.45cm}

\begin{minipage}{\textwidth}
{\normalsize \CorrespondingAuthor\par}
\end{minipage}

\end{titlepage}
\thispagestyle{empty}
#2
\clearpage
}

\newcommand{\SupplementaryContents}{%
{\large\bfseries Contents\par}
\medskip
\printcontents[supplement]{}{1}{\setcounter{tocdepth}{2}}%
}

\makeatletter
\newcommand{\StartSupplementaryMaterial}{%
\clearpage
\startcontents[supplement]
\setcounter{section}{0}
\setcounter{subsection}{0}
\setcounter{subsubsection}{0}
\setcounter{figure}{0}
\setcounter{table}{0}
\setcounter{algorithm}{0}
\counterwithout{equation}{section}
\setcounter{equation}{0}
\renewcommand{\thesection}{S\arabic{section}}
\renewcommand{\thefigure}{S\arabic{figure}}
\renewcommand{\thetable}{S\arabic{table}}
\renewcommand{\thealgorithm}{S\arabic{algorithm}}
\renewcommand{\theequation}{S\arabic{equation}}
\let\Hy@chapapp\Hy@chapterstring
\renewcommand{\theHsection}{supplement.\arabic{section}}
\renewcommand{\theHsubsection}{\theHsection.\arabic{subsection}}
\renewcommand{\theHsubsubsection}{\theHsubsection.\arabic{subsubsection}}
\renewcommand{\theHfigure}{supplement.\arabic{figure}}
\renewcommand{\theHtable}{supplement.\arabic{table}}
\def\theHalgorithm{supplement.\arabic{algorithm}}
\renewcommand{\theHequation}{supplement.\arabic{equation}}
\titleformat{\section}
  {\normalfont\Large\bfseries}
  {\thesection}
  {1em}
  {}
\captionsetup[figure]{name = Figure}
\captionsetup[table]{name = Table}
\floatname{algorithm}{Algorithm}
\captionsetup*[algorithm]{name = Algorithm}
\hypersetup{pageanchor=false}
\MakeManuscriptTitlePage
  {\pdfbookmark[0]{Supplementary Material}{supplementary-material}%
   Supplementary Material\par\vspace{0.35cm}{\large\ManuscriptTitle}}
  {\SupplementaryContents}
\pagenumbering{arabic}
\renewcommand{\thepage}{S\arabic{page}}
\hypersetup{pageanchor=true}
}
\makeatother

\hypersetup{pdftitle={Reference-based multiple imputation for recurrent events with a dependent terminal event}}
\ifAnonymous\hypersetup{pdfauthor={}}\else\hypersetup{pdfauthor={Divan A. Burger}}\fi

\newcommand{\Poisson}{\operatorname{Poisson}}
\newcommand{\GammaDist}{\operatorname{Gamma}}
\newcommand{\Indicator}{\mathbb{I}}
\newcommand{\Data}{\mathcal{O}}

\newcommand{\TableNote}[1]{\par\smallskip\begin{minipage}{\linewidth}\footnotesize\justifying\noindent\textit{Notes:} #1\end{minipage}}
\newtheorem{proposition}{Proposition}
\begin{document}
\hypersetup{pageanchor=false}
\MakeManuscriptTitlePage{\ManuscriptTitle}{\MainTitlePageContent}
\pagenumbering{arabic}
\hypersetup{pageanchor=true}

\section{Introduction}
\label{sec:introduction}

Recurrent events such as hospital admissions quantify a burden that is not captured by time to the first event alone. Follow-up can end before the analysis horizon, leaving subsequent events unobserved. Death instead terminates the opportunity for recurrence. When observation of both recurrence and vital status ends before the horizon while a participant is alive, uncertainty concerns future events and the time during which they can occur. Sensitivity analysis must address both processes, particularly when mortality is associated with recurrence propensity.

Reference-based multiple imputation uses a reference group to specify distributions for unobserved outcomes after an intercurrent event or loss of observation \citep{Carpenter2013,Keene2014}. For recurrent events, \citet{Gao2017} used a piecewise exponential model with gamma frailty, Bayesian parameter sampling, and bootstrap variance estimation. \citet{Diao2022} proposed a semiparametric frailty approach with nonparametric maximum likelihood estimation and asymptotic parameter draws. \citet{Fairfax2024} developed distributional imputation with a wild bootstrap variance procedure.

Related methods allow hazards after censoring to depart from the assigned treatment model for a single time-to-event endpoint \citep{Lu2015,Atkinson2019}, including an illness-death representation with an intercurrent event as an intermediate state \citep{Garcia2024}. Terminal event information has also been used for donor matching in recurrent histories under an assumption that data are missing at random (MAR) \citep{Wang2011}, and multiple imputation with delta adjustment has been used for sensitivity analysis in multistate models after loss to follow-up \citep{Zhang2024}. Joint frailty models provide an established framework for linking recurrence and death through shared participant heterogeneity \citep{Rondeau2007}.

We develop reference-based multiple imputation for cumulative recurrent event burden when observation of recurrence and death ends at a common censoring time. Separate borrowing weights modify the treatment effects on recurrence and mortality, conditional on baseline covariates and frailty. Observed histories are preserved, and the same posterior frailty draws are retained across scenarios. Four main scenarios retain the assigned treatment effects or remove them immediately after censoring for recurrence alone, mortality alone, or both. Intermediate weights retain part of each effect. For example, switching only the recurrence process to the reference treatment removes the treatment effect on recurrence while retaining its effect on mortality. These assumptions do not require a participant's marginal distribution of future outcomes to equal that of the reference group.

Separate borrowing can affect event burden in opposing directions. When treatment reduces both the recurrence intensity and mortality hazard, removing its recurrence effect can increase expected counts, whereas removing its mortality effect can reduce them by shortening survival. We therefore report mortality risk and restricted mean survival alongside the count contrast. Our contribution combines these borrowing rules in a joint completion framework and characterizes their implications for cumulative event burden.

For inference, Bayesian imputation is followed by a prespecified analysis of completed (imputed) datasets and pooling using Rubin's rules. Separate simulation studies assess model parameter recovery and the bias and interval coverage of treatment contrasts obtained after imputation.

The remainder of the paper is organized as follows. \mainsecref{sec:methods} develops the procedure, \mainsecref{sec:application} applies it to hospitalization and mortality in a heart failure trial subset, and \mainsecref{sec:simulation} reports the simulations. \mainsecref{sec:discussion} discusses interpretation and limitations.

\section{Methods}
\label{sec:methods}

\subsection{Observation structure and estimands}
\label{sec:target}

\subsubsection{Observed follow-up and analysis horizon}

Consider $n$ independent participants, indexed by $i=1,\ldots,n$, randomized to treatment $A_i\in\left\{0, 1\right\}$, where $A_i=0$ is the reference group, with a vector of $p$ baseline covariates $\bm Z_i$. All participants enter at time zero, measured from randomization. The indicator function $\Indicator\left(\cdot\right)$ equals one when its argument is true and zero otherwise. Let $D_i$ denote death time and $L_i$ a potential censoring time at which observation of both recurrence and vital status ends. Define the full observed endpoint and death indicator by
\begin{equation}
V_i=\min\left(D_i, L_i\right), \qquad
\delta_i=\Indicator\left(D_i\leq L_i\right).
\label{eq:observedendpoint}
\end{equation}
Let $N_i\left(t\right)$ denote the cumulative number of recurrent events experienced by participant $i$ from randomization through time $t$. The count remains constant after death: $N_i\left(t\right)=N_i\left(D_i\right)$ for $t>D_i$. Its observed history consists of event times through $V_i$ and the count $n_i^{\mathrm{fit}}=N_i\left(V_i\right)$. Treatment assignments, covariates, observed recurrent event histories, and survival observations $\left(V_i, \delta_i\right)$ across all participants form the observed dataset $\Data$.

A fixed horizon $\tau$ defines the outcome, rather than truncating the data used for fitting. Set
\begin{equation}
C_i=\min\left(V_i, \tau\right), \qquad
y_i^{\mathrm{obs}}=N_i\left(C_i\right), \qquad
I_i=\Indicator\left(\delta_i=0, \ V_i<\tau\right).
\label{eq:targetobservations}
\end{equation}
Only participants with $I_i=1$ require completion. If death is observed by $\tau$, the recurrent count is complete through death. If follow-up reaches $\tau$, the recurrent count, death indicator, and restricted lifetime through the horizon are known. Events after $\tau$ inform model fitting but do not enter $y_i^{\mathrm{obs}}$. The restricted lifetime $T_i=\min\left(D_i, \tau\right)$ is potentially unobserved when $I_i=1$: the participant may die after censoring but before the horizon.

The joint model is fitted without explicitly modeling censoring. This is justified when censoring depends only on observed history, with no additional dependence on unobserved outcomes or frailty. The parameters governing censoring are assumed to be distinct from those governing the event processes, with independent priors for the two sets of parameters. Frailty represents unmeasured differences in event propensity. The sensitivity analyses retain the distribution of the observed data and change the conditional distribution of unobserved outcomes through the borrowing rules in \mainsecref{sec:imputation}. The resulting distributions allow departures from the initial censoring assumption. Including frailty and applying reference borrowing does not, by itself, correct a censoring mechanism that depends on unobserved frailty.

The common observation endpoint matches the application input. If vital status is recorded after recurrence collection ends, that information must enter both fitting and imputation. In particular, a known death time or confirmed survival through $\tau$ fixes $T_i$; only recurrence then requires completion, conditional on that survival information. We focus on participants whose survival after censoring is unknown.

\subsubsection{Event burden and companion survival outcomes}

Let $\omega_R\in\left[0, 1\right]$ and $\omega_D\in\left[0, 1\right]$ denote the borrowing weights for recurrence and mortality, respectively, and write $\bm\omega=\left(\omega_R, \omega_D\right)$. For each component, a weight of zero retains the assigned treatment effect after censoring, whereas a weight of one removes that effect and uses the reference treatment contribution. Intermediate weights allow partial retention. Let $\E_{\bm\omega}$ and $\Pr_{\bm\omega}$ denote expectation and probability under the distribution obtained by combining the distribution of the observed data with the specified assumptions for unobserved outcomes. The mean count in treatment group $a\in\left\{0, 1\right\}$ and the contrast between groups are
\begin{equation}
\mu_a^{\bm\omega}\left(\tau\right)=\E_{\bm\omega}\left\{N_i\left(\tau\right)\middle| A_i=a\right\}, \qquad
\Delta^{\bm\omega}\left(\tau\right)=\mu_1^{\bm\omega}\left(\tau\right)-\mu_0^{\bm\omega}\left(\tau\right).
\label{eq:estimand}
\end{equation}
The expectation averages over baseline covariates, participant frailty, censoring times, and event outcomes. Randomization provides a common population distribution of baseline covariates across treatment groups. The weights specify assumptions about unobserved outcomes rather than treatment interventions observed in the trial. These assumptions cannot be distinguished using the observed data alone.

The target is the difference in mean cumulative event count between the active and reference groups, with all participants retained in the denominator. It measures events per participant rather than events per unit of survival time. Because shorter survival can reduce the opportunity to accumulate events, we also consider death risk by $\tau$ and restricted mean survival, the expected time alive up to $\tau$. Their contrasts are
\begin{equation}
\begin{split}
\Delta_D^{\omega_D}\left(\tau\right)&=\Pr_{\bm\omega}\left(D_i\leq\tau\middle| A_i=1\right)-\Pr_{\bm\omega}\left(D_i\leq\tau\middle| A_i=0\right), \\
\Delta_T^{\omega_D}\left(\tau\right)&=\E_{\bm\omega}\left(T_i\middle| A_i=1\right)-\E_{\bm\omega}\left(T_i\middle| A_i=0\right),
\end{split}
\label{eq:companiontargets}
\end{equation}
Under the proposed model, recurrence borrowing does not alter the mortality component, so these survival contrasts depend on $\omega_D$ but not $\omega_R$. The count contrast generally depends on both weights because death determines the time available for recurrence.

A treatment policy interpretation would concern outcomes regardless of treatment discontinuation and would require imputation assumptions appropriate to that estimand. In the application, the imputation boundary is recorded censoring, and treatment discontinuation is not documented.

\subsection{Joint recurrence and death model}
\label{sec:model}

\subsubsection{Shared Gaussian log frailty}

Conditional on treatment, covariates, and a random effect $b_i$ for participant $i$, assume an underlying nonhomogeneous Poisson recurrence process independent of death. Its intensity while alive and the death hazard are
\begin{equation}
\begin{split}
\lambda_i^R\left(t\middle| b_i\right)&=\lambda_0\left(t\right)\exp\left(\beta_R A_i+\bm\gamma_R^{\mathsf T}\bm Z_i+b_i\right), \\
h_i^D\left(t\middle| b_i\right)&=h_0\left(t\right)\exp\left(\beta_D A_i+\bm\gamma_D^{\mathsf T}\bm Z_i+\alpha b_i\right), \\
b_i&\overset{\mathrm{iid}}{\sim}\Normal\left(0, \sigma^2\right).
\end{split}
\label{eq:jointmodel}
\end{equation}
Throughout, $\Normal$ denotes a normal distribution parameterized by its mean and variance, respectively. Here, $\beta_R$ and $\beta_D$ are the treatment coefficients for recurrence and mortality, $\bm\gamma_R$ and $\bm\gamma_D$ are their vectors of covariate coefficients, and $\sigma^2>0$ is the variance of the shared random effect. Conditioning on treatment, baseline covariates, and model parameters is suppressed in the notation. The intensity of the stopped recurrence process additionally contains the indicator that the participant is still at risk, $\Indicator\left(t\leq D_i\right)$. Under the continuous model, a recurrence and death at exactly the same time have probability zero. The loading $\alpha$ links recurrence propensity to mortality and may be positive or negative. Given covariates and frailty, prior recurrent events do not themselves change the death hazard. The multiplicative recurrence frailty $\exp\left(b_i\right)$ has median one and mean $\exp\left(\sigma^2/2\right)$ conditional on $\sigma^2$. The baseline $\lambda_0$ is therefore a conditional intensity for $A_i=0$, $\bm Z_i=\bm 0$, and $b_i=0$, rather than a population marginal intensity. The same reference values define $h_0$.

\subsubsection{Baseline representation and priors}

Choose a grid of $K$ intervals with cutpoints $0=s_0<s_1<\cdots<s_K=H$, where $H\geq\max\left(\tau, \max_{1\leq i\leq n}V_i\right)$, so that it covers the analysis horizon and all observed follow-up, and retain it throughout estimation and imputation. The baseline recurrence intensity and mortality hazard are piecewise constant:
\begin{equation}
\lambda_0\left(t\right)=\exp\left(r_k\right), \qquad h_0\left(t\right)=\exp\left(d_k\right), \qquad
t\in\left(s_{k-1}, s_k\right].
\label{eq:baselines}
\end{equation}
Here, $r_k$ and $d_k$ denote the log baseline recurrence intensity and log baseline mortality hazard, respectively, in interval $\left(s_{k-1}, s_k\right]$, for $k=1,\ldots,K$. The cumulative baselines are $\Lambda_0\left(t\right)=\int_0^t\lambda_0\left(u\right)\,\mathrm du$ and $H_0\left(t\right)=\int_0^t h_0\left(u\right)\,\mathrm du$. All exposure integrals are exact for this specified model. The application uses eight intervals of equal width covering all observed follow-up.

The baseline log rates $r_k$ and $d_k$, every regression coefficient, and $\alpha$ have independent $\Normal\left(0, 5^2\right)$ priors. There is no separate intercept or smoothing prior across intervals. The precision of the Gaussian log frailty, $\xi=\sigma^{-2}$, has a $\GammaDist\left(0.5, 0.05\right)$ prior in shape and rate notation, independently of those coefficients and log rates. The choice of priors can influence inference when deaths are sparse. The same priors and fit to the observed data are used throughout the borrowing scenarios.

\subsubsection{Likelihood for the observed histories}

Write $\eta_{Ri}=\beta_R A_i+\bm\gamma_R^{\mathsf T}\bm Z_i$ and $\eta_{Di}=\beta_D A_i+\bm\gamma_D^{\mathsf T}\bm Z_i$, and let $t_{ij}$, $j=1,\ldots,n_i^{\mathrm{fit}}$, be the observed recurrence times, ordered within participant. Empty products equal one and empty sums equal zero. Conditional on frailty, the likelihood contribution, up to factors free of the parameters of the event model, is
\begin{equation}
\begin{split}
\mathcal L_i\left(\theta, b_i\right)={}&\left\{\prod_{j=1}^{n_i^{\mathrm{fit}}}\lambda_0\left(t_{ij}\right)\right\}
\exp\left\{n_i^{\mathrm{fit}}\left(\eta_{Ri}+b_i\right)-\Lambda_0\left(V_i\right)\exp\left(\eta_{Ri}+b_i\right)\right\}\\
&\times\left\{h_0\left(V_i\right)\exp\left(\eta_{Di}+\alpha b_i\right)\right\}^{\delta_i}
\exp\left\{-H_0\left(V_i\right)\exp\left(\eta_{Di}+\alpha b_i\right)\right\}.
\end{split}
\label{eq:likelihood}
\end{equation}
Here, $\theta$ collects the treatment and covariate coefficients, $\alpha$, $\xi$, and the baseline log rates. The notation $\mathcal L_i$ distinguishes the likelihood contribution from the potential censoring time $L_i$. Conditional on $b_i$, this contribution does not depend directly on $\xi$.

The recurrence contribution combines intensities at event times with the exponential of minus the cumulative intensity. The mortality contribution combines survival to $V_i$ with the death hazard when $\delta_i=1$. Integrating against the Gaussian density of $b_i$ gives the marginal likelihood contribution. Both recurrence and survival therefore inform the participant's posterior frailty.

The Poisson representation of this likelihood and the posterior sampling scheme are given in \appref{app:sampler}.

\subsection{Reference-based rules and conditional imputation}
\label{sec:imputation}

\subsubsection{Separate borrowing for recurrence and mortality}

For participants censored alive before $\tau$, define the recurrence intensity and death hazard after censoring by
\begin{equation}
\begin{split}
\lambda_i^{R, \omega_R}\left(t\middle| b_i\right)
&=\lambda_0\left(t\right)\exp\left\{\left(1-\omega_R\right)\beta_R A_i+\bm\gamma_R^{\mathsf T}\bm Z_i+b_i\right\}, \\
h_i^{D, \omega_D}\left(t\middle| b_i\right)
&=h_0\left(t\right)\exp\left\{\left(1-\omega_D\right)\beta_D A_i+\bm\gamma_D^{\mathsf T}\bm Z_i+\alpha b_i\right\}, 
\qquad C_i<t\leq\tau.
\end{split}
\label{eq:referenceintensity}
\end{equation}
The weights introduced in \mainsecref{sec:target} act on the log treatment effects. Partial borrowing therefore interpolates on the scale of the log intensity or log hazard; it does not assign a fraction of participants to a different distribution. Neither process changes in the reference arm. \maintabref{tab:HfScenarios} gives the four main scenarios used in the application.

\begin{table}[!htbp]
\centering
\small
\setlength{\tabcolsep}{5pt}
\captionsetup{justification=justified, singlelinecheck=false}
\caption{Reference borrowing after censoring for the four main scenarios.}
\label{tab:HfScenarios}
\begin{tabular}{@{}p{4.5cm} c c p{3.1cm} p{3.1cm}@{}}
\toprule
 & & & \multicolumn{2}{c}{\textbf{Treatment component after censoring}}\\
\cmidrule(l){4-5}
\textbf{Scenario} & $\bm{\omega_R}$ & $\bm{\omega_D}$ & \textbf{Recurrence} & \textbf{Mortality}\\
\midrule
Assigned treatment (MAR) & 0 & 0 & Assigned & Assigned\\
Recurrence switch & 1 & 0 & Reference & Assigned\\
Mortality switch & 0 & 1 & Assigned & Reference\\
Both switch & 1 & 1 & Reference & Reference\\
\bottomrule
\end{tabular}
\TableNote{In the application, recurrent events are hospitalizations and the terminal event is death. Each switch removes the treatment coefficient in the active arm from the specified conditional process after censoring. Observed histories, covariates, participant effects drawn from their posterior distribution, and the association parameter are retained. Continuation under assigned treatment is labeled MAR; intermediate weights in $\left[0, 1\right]$ are also permitted.}
\end{table}

Every rule retains the observed history, the same participant effects drawn from their posterior distribution, and the association parameter. The model is fitted once to the observed data, and its joint draws are common to all scenarios. A full switch is therefore a jump to the reference treatment component of the conditional process. Even switching both components does not replace a participant's marginal future distribution with that of a randomly chosen reference participant, because the frailty posterior still reflects the participant's assigned treatment and observed history. No new population frailty is drawn at censoring.

The weights specify distinct extrapolations rather than estimated treatment changes. Recurrence borrowing does not alter the conditional death hazard. Allowing newly imputed recurrences to change mortality risk would require the death hazard to depend on the accumulating recurrence history.

\subsubsection{Death first, then recurrence}

Write $\bm b=\left(b_1,\ldots,b_n\right)^{\mathsf T}$ and $\Theta=\left(\theta, \bm b\right)$ for the model parameters together with all participant effects. Let $\pi\left(\Theta\middle|\Data\right)$ denote their joint posterior distribution. Conditioning an intensity or hazard on $\Theta$ means evaluating it using the parameters and participant effect in that joint draw. Markov chain Monte Carlo (MCMC) targeting this posterior supplies retained joint draws $\Theta^{\left(m\right)}$, $m=1,\ldots,M$, where $M\geq2$ is the number of imputations. Each scenario uses the same draws, with their chain and iteration indices retained for numerical error calculations. For a participant with $I_i=1$, conditional survival at a fixed draw $\Theta$ under the chosen mortality weight is
\begin{equation}
S_i^{\omega_D}\left(t\middle| C_i, \Theta\right)
=\exp\left\{-\int_{C_i}^{t}h_i^{D, \omega_D}\left(u\middle| \Theta\right)\,\mathrm du\right\}, 
\qquad C_i\leq t\leq\tau.
\label{eq:conditionalsurvival}
\end{equation}
The survival distribution starts at censoring, conditional on being alive then; the switch does not alter earlier survival or refit the posterior frailty. Draw an exponential random variable with mean one and invert the cumulative hazard after censoring. If the draw exceeds the cumulative hazard to $\tau$, set the completed endpoint to $\tau$ with no death by the horizon; otherwise retain the sampled death time. Write the completed endpoint as $T_i^{\omega_D, \left(m\right)}$. The completed indicator $\delta_i^{\tau, \omega_D, \left(m\right)}$ equals one if a death is generated by $\tau$ and zero otherwise. Thus, a participant surviving beyond the horizon has endpoint $\tau$ and death indicator zero; generating a death time beyond $\tau$ is unnecessary.

Under the model, conditional on $\Theta$, the underlying recurrence process is a nonhomogeneous Poisson process independent of the death time. Given the completed endpoint and the joint draw, the missing recurrent count therefore satisfies
\begin{equation}
\begin{split}
\left.M_i^{\bm\omega, \left(m\right)}\middle| \Data, \Theta^{\left(m\right)}, T_i^{\omega_D, \left(m\right)}\right.
&\sim\Poisson\left\{\Lambda_{i,\mathrm{mis}}^{\omega_R}\left(T_i^{\omega_D, \left(m\right)}, \Theta^{\left(m\right)}\right)\right\}, \\
\Lambda_{i,\mathrm{mis}}^{\omega_R}\left(t, \Theta\right)&=I_i\int_{C_i}^{t}\lambda_i^{R, \omega_R}\left(u\middle| \Theta\right)\,\mathrm du, \qquad C_i\leq t\leq\tau.
\end{split}
\label{eq:poissoncompletion}
\end{equation}
Here, $\Lambda_{i,\mathrm{mis}}^{\omega_R}$ is the integrated recurrence intensity over the missing observation period, and $\Poisson$ is parameterized by its mean. The completed count is $Y_i^{\bm\omega, \left(m\right)}=y_i^{\mathrm{obs}}+M_i^{\bm\omega, \left(m\right)}$. For $I_i=0$, set the missing count to zero, $T_i^{\omega_D, \left(m\right)}=C_i$, and $\delta_i^{\tau, \omega_D, \left(m\right)}=\delta_i\Indicator\left(V_i\leq\tau\right)$ in every scenario. Thus, known terminal histories and observed events are preserved, and no recurrence is generated after death. Individual recurrence times are unnecessary when the analysis of completed datasets uses only total counts. Expressions for missing quantities are defined as zero when $I_i=0$, without evaluating a survival distribution after an observed death.

Before conditioning on the completed endpoint, the missing count has a mixed Poisson distribution because the available survival period is random. Death and count completions use independent draws from the uniform distribution on $\left(0, 1\right)$ within each participant and imputation: one supplies the exponential draw for hazard inversion and the other enters the Poisson quantile function. Uniforms are independent across participants and imputations but shared across scenarios to reduce numerical variation in comparisons. Scenarios with the same mortality weight reuse their terminal completions. Each scenario retains its specified marginal completion law.

\subsubsection{Integrating future survival and recurrence}

For participant $i$, the expected missing count conditional on $\Data$ and one joint draw $\Theta$ under weights $\bm\omega$ is
\begin{equation}
\mu_{i,\mathrm{mis}}^{\bm\omega}\left(\Theta\right)=I_i\int_{C_i}^{\tau}\lambda_i^{R, \omega_R}\left(t\middle| \Theta\right)
S_i^{\omega_D}\left(t\middle| C_i, \Theta\right)\,\mathrm dt.
\label{eq:expectedmissing}
\end{equation}
This expectation integrates over the unknown terminal endpoint and future recurrences while conditioning on the joint draw. It is a conditional mean of the missing count for participant $i$, distinct from the population mean $\mu_a^{\bm\omega}\left(\tau\right)$ in \eqref{eq:estimand}. Exact expressions for the piecewise model, including survival moments, are given in \appref{app:completion}.

Let $n_a=\sum_{i=1}^n\Indicator\left(A_i=a\right)$ be the number assigned to arm $a$, with $n_a\geq2$, and set $w_i=A_i/n_1-\left(1-A_i\right)/n_0$. All sums over participants run from $1$ to $n$, and all sums over imputations run from $1$ to $M$, unless stated otherwise. The imputed and integrated count contrasts are
\begin{equation}
\begin{split}
Q_m^{\bm\omega}&=\sum_i w_iY_i^{\bm\omega, \left(m\right)}, \qquad
Q_{m, \mathrm{int}}^{\bm\omega}=\sum_i w_i\left\{y_i^{\mathrm{obs}}+\mu_{i,\mathrm{mis}}^{\bm\omega}\left(\Theta^{\left(m\right)}\right)\right\}, \\
\widehat\Delta_M^{\bm\omega}&=M^{-1}\sum_m Q_m^{\bm\omega}, \qquad
\widehat\Delta_{M, \mathrm{int}}^{\bm\omega}=M^{-1}\sum_mQ_{m, \mathrm{int}}^{\bm\omega}.
\end{split}
\label{eq:miestimator}
\end{equation}
\appref{app:completion} shows that integration removes predictive completion noise while preserving the conditional expectation and, under the conditions stated there, the limiting functional estimated by the procedure. It does not remove uncertainty from the joint posterior draws. The reported analysis uses integer counts, binary death indicators, and sampled restricted lifetimes for both estimates and variance estimates from completed datasets. Integrated moments are numerical diagnostics; substituting them into an ordinary variance formula for complete outcomes would discard completion variation.

\subsubsection{Direction of sensitivity analysis}

For a participant in the active arm who requires completion, recurrence borrowing multiplies the expected missing count at fixed $\omega_D$ by $\exp\left(-\omega_R\beta_R\right)$ relative to $\omega_R=0$. At draws with $\beta_R\leq0$, increasing recurrence borrowing therefore increases or preserves that mean. At draws with $\beta_D\leq0$, increasing mortality borrowing decreases or preserves both the expected restricted lifetime and the expected missing count at fixed $\omega_R$. Common uniforms give corresponding orderings of sampled counts. These opposing directions explain why switching both components does not automatically produce the largest count contrast.

\appref{app:ordering} gives the derivatives and coupling argument. These statements condition on the joint draw; negative posterior means alone do not establish an ordering after averaging over draws. They also do not establish conservative intervals or tests.

\subsection{Posterior computation and checking}
\label{sec:computation}

For piecewise constant recurrence intensities and death hazards, the likelihoods for both observed event processes can be represented by Poisson contributions with the actual interval event count and an offset equal to the logarithm of observed exposure. The death component has at most one event per participant; its representation does not make repeated death possible. The program verifies every interval's event count, exposure, and participant index against the raw history before fitting. Tied recorded times follow a documented interval convention, while the model in continuous time assigns probability zero to exact event ties.

We use a Gibbs sampler with adaptive rejection sampling for the scalar full conditional distributions of baseline log rates, regression coefficients, $\alpha$, and participant frailties \citep{GilksWild1992}. Frailty precision has a conjugate gamma update. Additional Gaussian moves jointly update frailties and coefficients while leaving the likelihood unchanged. The conditional distributions and sampling policy are given in \appref{app:sampler}. Each completion uses all parameters and participant effects from the same retained iteration.

Two chains are monitored using the rank-normalized split convergence statistic $\widehat R$ and bulk and tail effective sample sizes, which describe sampling information in the center and tails of the posterior \citep{Vehtari2021}. The implementation requires $\widehat R\leq1.05$ and both effective sample sizes to be at least 400 for every monitored quantity, with bounded automatic extensions when these criteria are unmet. Warmup is excluded; all subsequently retained draws are used without thinning. Sampling flags are recorded separately from checks of the observed histories and predictive completion.

\mainalgref{alg:completion} summarizes the procedure from model fitting to pooled contrasts. The application uses R~4.5.2 \citep{RCore2025}, with the sampler implemented using Rcpp~1.1.1 \citep{EddelbuettelFrancois2011} and diagnostics calculated using \texttt{posterior}~1.7.0 \citep{Burkner2026}.

\begin{algorithm}[tbp]
\caption{Reference-based completion with separate recurrence and mortality borrowing.}
\label{alg:completion}
\begin{minipage}{\linewidth}\small
\begin{enumerate}[leftmargin=*,itemsep=3pt,topsep=3pt]
\item Construct the full observed histories through $V_i$ and the target information in \eqref{eq:targetobservations}. Identify participants censored alive before $\tau$.
\item Audit the two likelihood components and fit the joint model once using all available follow-up.
\item Run the posterior sampler, apply the monitoring and extension rules in \appref{app:sampler}, and retain all $M$ draws after warmup with their chain and iteration indices.
\item For each joint draw and distinct mortality weight, complete the terminal endpoint for participants with $I_i=1$ using \eqref{eq:conditionalsurvival}. Reuse the death uniforms across mortality weights and the completed endpoints within a mortality weight.
\item For each pair of borrowing weights, sample missing recurrent counts before each participant's completed terminal endpoint using \eqref{eq:poissoncompletion}. Share count uniforms across scenarios, preserve observed outcomes, and calculate integrated completion moments separately.
\item Analyze each completed dataset and pool estimates and variances using \eqref{eq:rubin}. Calculate Monte Carlo errors allowing for dependence within chains, and report diagnostic flags.
\end{enumerate}
\end{minipage}
\end{algorithm}

\subsection{Analysis of completed datasets}
\label{sec:uncertainty}

\subsubsection{Rubin pooling}

Each completed dataset supplies an unadjusted difference between arm means and a separate variance estimate for each arm. For counts, let $s_{am}^{2, \bm\omega}$ denote the sample variance in arm $a$ and imputation $m$ under scenario $\bm\omega$. The variance within an imputation, its average, and the variance between imputed contrasts are
\begin{equation}
U_m^{\bm\omega}=\frac{s_{1m}^{2, \bm\omega}}{n_1}+\frac{s_{0m}^{2, \bm\omega}}{n_0}, \qquad
\overline U^{\bm\omega}=\frac{1}{M}\sum_m U_m^{\bm\omega}, \qquad
B^{\bm\omega}=\frac{1}{M-1}\sum_m\left(Q_m^{\bm\omega}-\widehat\Delta_M^{\bm\omega}\right)^2.
\label{eq:withinbetween}
\end{equation}
The Rubin variance estimate $U_{\mathrm{tot}}^{\bm\omega}$ and corresponding interval are
\begin{equation}
U_{\mathrm{tot}}^{\bm\omega}=\overline U^{\bm\omega}+\left(1+M^{-1}\right)B^{\bm\omega}, \qquad
\widehat\Delta_M^{\bm\omega}\ \pm\ t_{\nu, 0.975}\sqrt{U_{\mathrm{tot}}^{\bm\omega}}.
\label{eq:rubin}
\end{equation}
Here, $t_{\nu, 0.975}$ is the 97.5th percentile of a Student~$t$ distribution with $\nu$ degrees of freedom, suppressing its dependence on the outcome and scenario. The implementation combines Welch degrees of freedom for complete outcomes with the Barnard-Rubin adjustment \citep{Rubin1987,BarnardRubin1999}; \appref{app:pooling} gives the exact formulas. The same procedure is applied to completed death indicators and restricted lifetimes. The conventional corrections involving $M$ are retained, although successive imputations inherit dependence from the MCMC draws; Monte Carlo error is estimated separately from the chain sequences. The $t$ approximation is not exact for these count, binary, and time outcomes, and intervals are not clipped to their parameter bounds.

When every target outcome is observed, all completed datasets coincide and $B^{\bm\omega}=0$. The program then uses the ordinary Welch interval for complete outcomes. The fully observed analysis is therefore an essential simulation benchmark: its calibration must be evaluated alongside any additional effect of imputation.

\subsubsection{Numerical error and inferential interpretation}

Monte Carlo standard errors (MCSEs) measure numerical variation from sampling and completion for a fixed dataset. They are calculated from each contrast's chain sequences using \texttt{posterior::mcse\_mean}, which accounts for serial dependence, rather than $\sqrt{B^{\bm\omega}/M}$. They differ from the inferential standard error $\sqrt{U_{\mathrm{tot}}^{\bm\omega}}$. Checks also compare sampled and integrated contrasts, assess stability over fixed prefixes within chains, and use paired sequences to measure numerical error in differences between scenarios.

The imputation and unadjusted analyses can be uncongenial, meaning that they may not correspond to a single compatible statistical model \citep{Bartlett2023,BartlettHughes2020}. Information anchoring preserves the proportion of information about the treatment contrast lost to missingness between the primary and sensitivity analyses. Results establishing this property in particular longitudinal settings do not automatically extend to a count outcome stopped at dependent death \citep{Cro2019}. We assess bias, interval coverage, and interval width in \mainsecref{sec:simulation}.

\section{Application to HF-ACTION}
\label{sec:application}

\subsection{Data and analysis specification}

We analyzed the public HF-ACTION subgroup distributed as \texttt{hfaction} in the R package \texttt{rmt} \citep{RmtData,OConnor2009}. It comprises participants with nonischemic heart failure and a baseline cardiopulmonary exercise test duration of at most nine minutes. The extract records recurrent hospitalizations for any cause, death and censoring times, randomized treatment, and an indicator of age 60 years or older. The comparison is exercise training plus usual care versus usual care in this selected subgroup.

The outcome horizon was two years. \maintabref{tab:HfObserved} summarizes the observed outcomes and participants requiring completion. Both model components included treatment and the age indicator, so $p=1$ and $\bm Z_i$ contains the indicator of age 60 years or older. All available follow-up informed model fitting, with eight baseline intervals of equal width covering the observed support. Recorded hospitalizations at time zero and at an observation endpoint were retained in the likelihood; gaps of zero length were omitted only from residual plots (\suppsecref{supp:model-diagnostics}, Supporting Information).

No events were artificially masked. Recorded censoring was treated as the end of observation for both hospitalization and vital status. The extract lacks treatment discontinuation dates and reasons for censoring, so the scenarios represent hypothetical extrapolations rather than documented loss of treatment benefit. We applied \mainalgref{alg:completion} to the four scenarios in \maintabref{tab:HfScenarios}, using every retained draw as an imputation.

\begin{table}[!htbp]
\begingroup
\centering
\small
\setlength{\tabcolsep}{4pt}
\renewcommand{\arraystretch}{1.12}
\captionsetup{justification=justified,singlelinecheck=false,font=small}
\caption{Observed data over 2 years in the public HF-ACTION subset.}
\label{tab:HfObserved}
\begin{tabular}{@{}lS[table-format=3.1]@{\,}r@{\hspace{16pt}}S[table-format=3.1]@{\,}r@{}}
\toprule
\textbf{Measure} & \multicolumn{2}{l}{\textbf{Usual care}} & \multicolumn{2}{l@{}}{\textbf{Exercise}} \\
\midrule
Participants & 221 &  & 205 &  \\
Observed hospitalizations & 426 &  & 342 &  \\
Observed deaths & 42 &  & 23 &  \\
Observed person-years & 373.8 &  & 357.8 &  \\
Alive and observed through the horizon & 129 &  & 122 &  \\
Censored alive before the horizon, $n$ (\%) & 50 & \mbox{(\tablenum[table-format=2.1]{22.6})} & 60 & \mbox{(\tablenum[table-format=2.1]{29.3})} \\
\bottomrule
\end{tabular}
\par\vspace{4pt}
\begin{minipage}{\linewidth}
\footnotesize\justifying\noindent\textit{Notes:} Only participants censored alive before 2 years require imputation. Percentages use the number of participants in each arm as the denominator. Observed hospitalizations and person-time stop at the earliest of recorded censoring, death, and the analysis horizon. All available observed follow-up, including follow-up beyond the horizon, enters model fitting. The public dataset comprises participants with nonischemic heart failure and baseline cardiopulmonary exercise test duration of at most 9 minutes; it is a subset of the trial.
\end{minipage}
\endgroup
\end{table}

\subsection{Hospitalization and survival results}

\begin{figure}[!htbp]
\centering
\includegraphics[width=\linewidth]{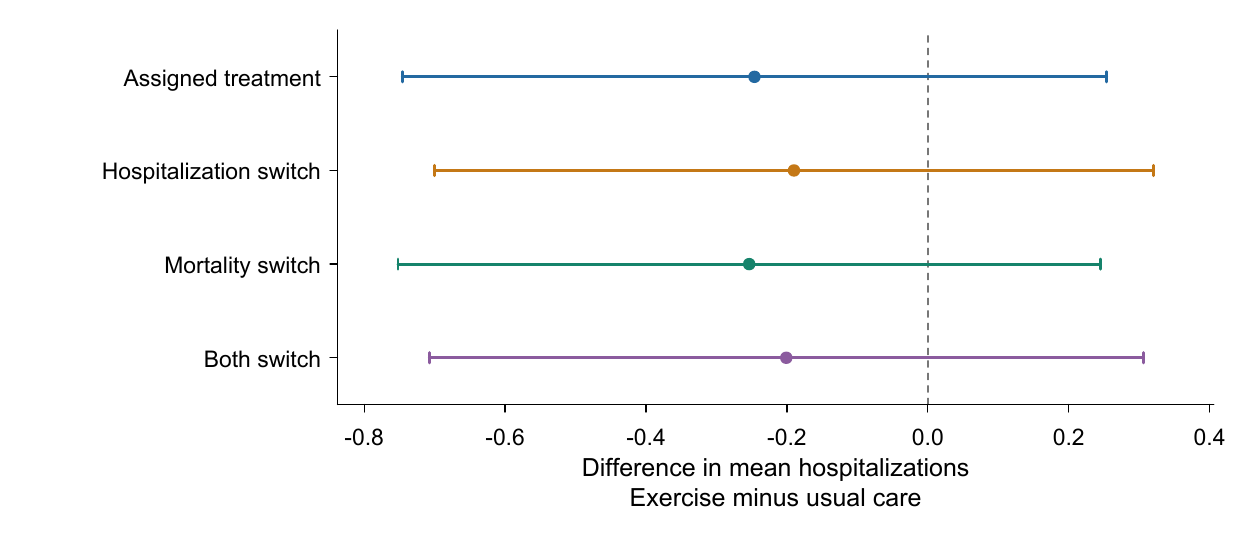}
\caption{Difference in mean hospitalizations through two years under separate borrowing assumptions after censoring. Points show differences between exercise and usual care and bars show 95\% Rubin intervals. Counts stop at death or the horizon, with all participants retained in the denominator. The four scenarios are defined in \maintabref{tab:HfScenarios}; switching mortality can change the period over which hospitalizations accumulate.}
\label{fig:HfSensitivity}
\end{figure}

Estimated mean hospitalization burden was lower with exercise under every scenario, although all Rubin intervals included zero (\mainfigref{fig:HfSensitivity}). Numerical estimates for hospitalization and survival are reported in \suppsecref{supp:application-results} of the Supporting Information (\supptabref{tab:HfHospitalizations} and \supptabref{tab:HfSurvival}). Switching hospitalization alone attenuated this difference. Switching mortality shortened the time available to accumulate events and partly offset that attenuation when both components switched. Usual care estimates were unchanged, as required by the borrowing rules.

\begin{figure}[!htbp]
\centering
\includegraphics[width=0.92\linewidth]{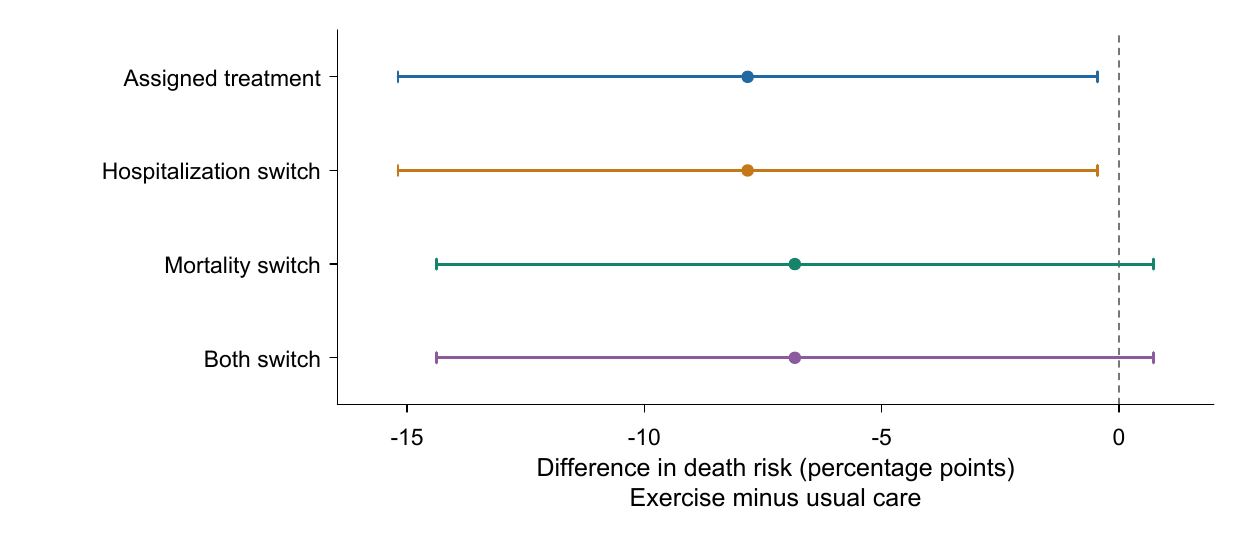}
\par\medskip
\includegraphics[width=0.92\linewidth]{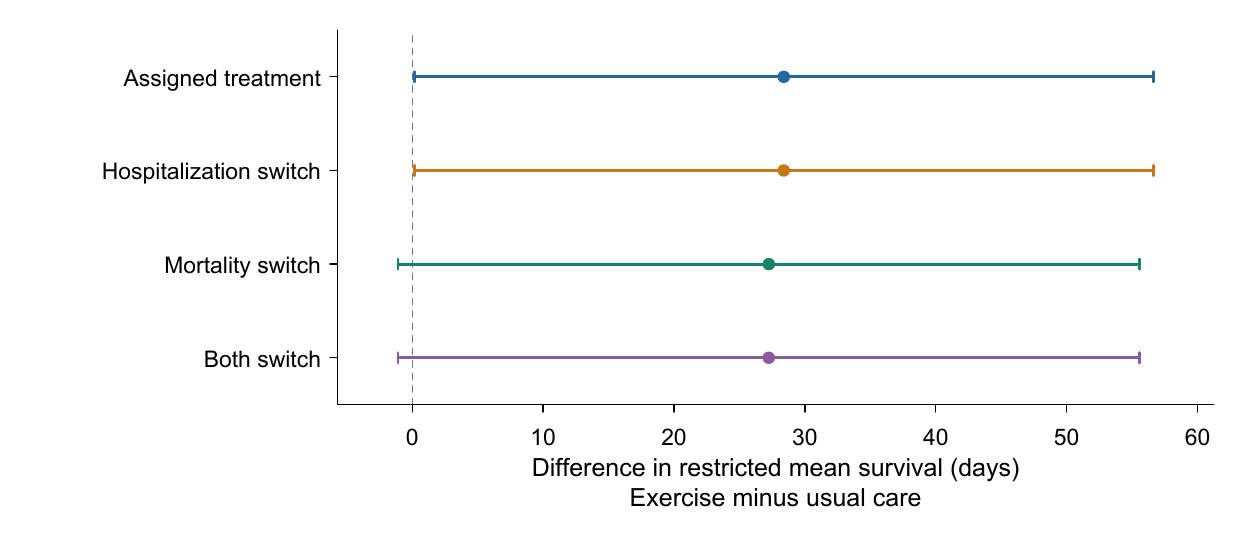}
\caption{Companion survival contrasts through two years: difference in death risk in percentage points (upper panel) and restricted mean survival difference in days (lower panel). Points show differences between exercise and usual care and bars show 95\% Rubin intervals. Results coincide within a mortality borrowing rule because the same terminal completions are used; hospitalization borrowing alone does not alter the conditional death hazard.}
\label{fig:HfSurvivalSensitivity}
\end{figure}

Mortality borrowing modestly attenuated the estimated survival advantage of exercise (\mainfigref{fig:HfSurvivalSensitivity}; \supptabref{tab:HfSurvival}, Supporting Information). Survival intervals excluded zero under continuation and included it under reference mortality, but their bounds were close to zero, and the point estimates changed little.

\subsection{Model estimates and diagnostics}

Posterior parameter summaries are provided in \supptabref{tab:HfModelParameters} of the Supporting Information. The positive association estimate indicates that greater latent hospitalization propensity is associated with a higher mortality hazard, conditional on treatment and age.

Survival results coincide within each mortality rule because those scenarios use identical terminal completions. \suppsecref{supp:imputation-diagnostics} of the Supporting Information reports the amounts imputed (\supptabref{tab:HfBurden}) and numerical precision (\supptabref{tab:HfNumericalPrecision}). Completion noise was small relative to inferential uncertainty, and sampled contrasts agreed closely with their integrated counterparts.

Completion checks confirmed preservation of observed outcomes, nonnegative integer counts ending at death or the horizon, and agreement of reference group and survival completions where required. All monitored quantities met the sampling criteria without additional blocks. Posterior score checks, which assess whether mean derivatives of the log posterior are close to zero, raised no flags.

\suppsecref{supp:model-diagnostics} of the Supporting Information presents comparisons of observed events and fitted integrated intensities (\suppfigref{fig:SuppModelObservedFit}), estimated baseline rates (\suppfigref{fig:SuppModelBaselineHazards}), and Cox-Snell diagnostics (\suppfigref{fig:SuppModelCoxSnell}). The recurrence residual curve was close to the exponential reference, whereas the death curve showed systematic departures. These descriptive checks reuse fitted participant effects and observed histories; they do not validate the distribution of missing outcomes.

\section{Simulation studies}
\label{sec:simulation}

The evaluation distinguishes estimation of the joint model from inference after multiple imputation, following the framework of aims, data generating mechanisms, estimands, methods, and performance measures \citep{Morris2019}. Each setting used 500 independent replications. Generating settings and additional results are provided in \suppsecref{supp:simulation} of the Supporting Information, with the design in \supptabref{tab:SimulationDesign} and computational details in \suppsecref{supp:simulation-design}.

\subsection{Study 1: joint model estimation}
\label{sec:simulation-recovery}

Four scenarios cross two sample sizes with two levels of association between recurrence and death. Participants are allocated equally to treatment groups, with a binary baseline covariate independent of treatment and shared Gaussian log frailty. The recurrence intensity and death hazard are piecewise constant on four equal intervals. The censoring endpoint $L_i$ is the smaller of an independent exponential censoring time and the administrative horizon; observation ends at $V_i$ in \eqref{eq:observedendpoint}. Rates and follow-up duration are informed by the application, with fewer baseline intervals for these smaller samples. Generating parameters are fixed across replications within each scenario, and the generating and fitted baseline representations agree.

Each dataset is fitted using the priors in \mainsecref{sec:model} and the sampler in \appref{app:sampler}. We assess bias and root mean squared error (RMSE) of posterior means, empirical standard deviations, average posterior standard deviations, and coverage of central 95\% credible intervals. Targets include the regression and association coefficients, the variance $\sigma^2$ of the Gaussian log frailty, and both cumulative baselines. Monte Carlo errors describe uncertainty in the estimated performance measures. Finite estimates and valid intervals determine their respective denominators; numerical flags do not exclude otherwise available results. Failures and diagnostic flags are recorded separately.

\maintabref{tab:ParameterRecovery} shows small bias for most regression coefficients and the frailty variance, with average posterior standard deviations generally close to empirical standard deviations. Estimation became more precise at the larger sample size. Under stronger association, the association coefficient showed upward bias, posterior standard deviations below empirical standard deviations, and coverage below nominal; these discrepancies were smaller at the larger sample size. Some other parameters also showed modest undercoverage. Cumulative baseline results are reported in \suppsecref{supp:simulation-recovery} (\supptabref{tab:CumulativeBaselineRecovery}) of the Supporting Information. All fits completed and met the MCMC criteria. Fits with occasional posterior score flags were retained in the summaries.

\begin{table}[!htbp]
\begingroup
\centering
\small
\setlength{\tabcolsep}{4pt}
\renewcommand{\arraystretch}{1.08}
\captionsetup{justification=justified,singlelinecheck=false,font=small}
\caption{Recovery of regression coefficients, association, and frailty variance using the custom Gibbs sampler.}
\label{tab:ParameterRecovery}
\begin{tabular}{@{}l S[table-format=-1.3] S[table-format=-1.3] @{\,} l *{3}{S[table-format=1.3]} S[table-format=2.1] @{\,} l@{}}
\toprule
\textbf{Parameter} & \multicolumn{1}{l}{\textbf{Truth}} & \multicolumn{2}{l}{\textbf{Bias (MCSE)}} & \multicolumn{1}{l}{\textbf{RMSE}} & \multicolumn{1}{l}{\textbf{Emp. SD}} & \multicolumn{1}{l}{\textbf{Post. SD}} & \multicolumn{2}{l@{}}{\shortstack[l]{\textbf{Coverage, \%}\\\textbf{(MCSE)}}} \\
\midrule
\multicolumn{9}{@{}l}{\textbf{\boldmath$n=200$ and $\alpha=0.5$}}\\*
$\beta_R$ & -0.288 & -0.019 & \mbox{(\tablenum[table-format=1.3]{0.009})} & 0.194 & 0.193 & 0.194 & 95.2 & \mbox{(\tablenum[table-format=1.1]{1.0})} \\
$\gamma_R$ & 0.223 & -0.013 & \mbox{(\tablenum[table-format=1.3]{0.009})} & 0.198 & 0.198 & 0.195 & 94.4 & \mbox{(\tablenum[table-format=1.1]{1.0})} \\
$\beta_D$ & -0.357 & -0.010 & \mbox{(\tablenum[table-format=1.3]{0.015})} & 0.343 & 0.343 & 0.335 & 94.4 & \mbox{(\tablenum[table-format=1.1]{1.0})} \\
$\gamma_D$ & 0.405 & -0.001 & \mbox{(\tablenum[table-format=1.3]{0.015})} & 0.346 & 0.347 & 0.336 & 95.4 & \mbox{(\tablenum[table-format=1.1]{0.9})} \\
$\alpha$ & 0.500 & 0.037 & \mbox{(\tablenum[table-format=1.3]{0.011})} & 0.248 & 0.245 & 0.240 & 95.8 & \mbox{(\tablenum[table-format=1.1]{0.9})} \\
$\sigma^2$ & 1.000 & 0.010 & \mbox{(\tablenum[table-format=1.3]{0.008})} & 0.184 & 0.184 & 0.193 & 96.2 & \mbox{(\tablenum[table-format=1.1]{0.9})} \\
\addlinespace[4pt]
\multicolumn{9}{@{}l}{\textbf{\boldmath$n=200$ and $\alpha=0.9$}}\\*
$\beta_R$ & -0.288 & -0.011 & \mbox{(\tablenum[table-format=1.3]{0.008})} & 0.189 & 0.189 & 0.195 & 95.0 & \mbox{(\tablenum[table-format=1.1]{1.0})} \\
$\gamma_R$ & 0.223 & 0.000 & \mbox{(\tablenum[table-format=1.3]{0.009})} & 0.202 & 0.202 & 0.195 & 93.4 & \mbox{(\tablenum[table-format=1.1]{1.1})} \\
$\beta_D$ & -0.357 & -0.056 & \mbox{(\tablenum[table-format=1.3]{0.016})} & 0.360 & 0.356 & 0.355 & 94.8 & \mbox{(\tablenum[table-format=1.1]{1.0})} \\
$\gamma_D$ & 0.405 & 0.020 & \mbox{(\tablenum[table-format=1.3]{0.016})} & 0.360 & 0.360 & 0.356 & 94.8 & \mbox{(\tablenum[table-format=1.1]{1.0})} \\
$\alpha$ & 0.900 & 0.137 & \mbox{(\tablenum[table-format=1.3]{0.015})} & 0.364 & 0.337 & 0.287 & 91.4 & \mbox{(\tablenum[table-format=1.1]{1.3})} \\
$\sigma^2$ & 1.000 & 0.011 & \mbox{(\tablenum[table-format=1.3]{0.009})} & 0.202 & 0.202 & 0.201 & 94.6 & \mbox{(\tablenum[table-format=1.1]{1.0})} \\
\addlinespace[4pt]
\multicolumn{9}{@{}l}{\textbf{\boldmath$n=300$ and $\alpha=0.5$}}\\*
$\beta_R$ & -0.288 & 0.001 & \mbox{(\tablenum[table-format=1.3]{0.007})} & 0.163 & 0.163 & 0.159 & 95.2 & \mbox{(\tablenum[table-format=1.1]{1.0})} \\
$\gamma_R$ & 0.223 & -0.002 & \mbox{(\tablenum[table-format=1.3]{0.008})} & 0.168 & 0.168 & 0.159 & 94.0 & \mbox{(\tablenum[table-format=1.1]{1.1})} \\
$\beta_D$ & -0.357 & -0.013 & \mbox{(\tablenum[table-format=1.3]{0.012})} & 0.263 & 0.263 & 0.267 & 95.6 & \mbox{(\tablenum[table-format=1.1]{0.9})} \\
$\gamma_D$ & 0.405 & 0.002 & \mbox{(\tablenum[table-format=1.3]{0.012})} & 0.260 & 0.260 & 0.268 & 95.4 & \mbox{(\tablenum[table-format=1.1]{0.9})} \\
$\alpha$ & 0.500 & 0.011 & \mbox{(\tablenum[table-format=1.3]{0.009})} & 0.200 & 0.200 & 0.188 & 93.6 & \mbox{(\tablenum[table-format=1.1]{1.1})} \\
$\sigma^2$ & 1.000 & 0.014 & \mbox{(\tablenum[table-format=1.3]{0.007})} & 0.158 & 0.158 & 0.156 & 92.6 & \mbox{(\tablenum[table-format=1.1]{1.2})} \\
\addlinespace[4pt]
\multicolumn{9}{@{}l}{\textbf{\boldmath$n=300$ and $\alpha=0.9$}}\\*
$\beta_R$ & -0.288 & -0.006 & \mbox{(\tablenum[table-format=1.3]{0.007})} & 0.150 & 0.150 & 0.160 & 96.2 & \mbox{(\tablenum[table-format=1.1]{0.9})} \\
$\gamma_R$ & 0.223 & -0.006 & \mbox{(\tablenum[table-format=1.3]{0.007})} & 0.155 & 0.155 & 0.160 & 95.6 & \mbox{(\tablenum[table-format=1.1]{0.9})} \\
$\beta_D$ & -0.357 & -0.038 & \mbox{(\tablenum[table-format=1.3]{0.013})} & 0.283 & 0.281 & 0.281 & 94.8 & \mbox{(\tablenum[table-format=1.1]{1.0})} \\
$\gamma_D$ & 0.405 & 0.009 & \mbox{(\tablenum[table-format=1.3]{0.013})} & 0.286 & 0.286 & 0.281 & 95.4 & \mbox{(\tablenum[table-format=1.1]{0.9})} \\
$\alpha$ & 0.900 & 0.072 & \mbox{(\tablenum[table-format=1.3]{0.010})} & 0.238 & 0.227 & 0.211 & 93.0 & \mbox{(\tablenum[table-format=1.1]{1.1})} \\
$\sigma^2$ & 1.000 & 0.027 & \mbox{(\tablenum[table-format=1.3]{0.007})} & 0.163 & 0.161 & 0.164 & 94.8 & \mbox{(\tablenum[table-format=1.1]{1.0})} \\
\bottomrule
\end{tabular}
\par\vspace{4pt}
\noindent\begin{minipage}{\linewidth}\footnotesize\justifying\noindent\textit{Notes:} Bias and RMSE use posterior means. Emp. SD is the empirical standard deviation of those means; Post. SD is the average posterior standard deviation. Coverage is the percentage of 95\% credible intervals containing the generating value. Parentheses contain Monte Carlo standard errors (MCSEs), in percentage points for coverage.
\end{minipage}
\endgroup
\end{table}

\FloatBarrier
\subsection{Study 2: completion and interval performance}
\label{sec:simulation-completion}

This study uses the smaller sample size and weaker association from Study~1, with the same baseline rates, covariate distribution, and potential censoring mechanism. We evaluate continuation under assigned treatment and switching both components to reference, corresponding to $\bm\omega=\left(0, 0\right)$ and $\bm\omega=\left(1, 1\right)$. Each simulated trial supplies a common observed history. For participants censored alive, separate future histories are generated under each rule, retaining the generated frailty and stopping recurrence at death or the horizon. Each imputation rule is assessed against its matching generating rule.

The joint model is fitted once per trial using only the observed histories. Generated frailties and future outcomes are excluded from fitting and imputation. All retained posterior draws supply imputations, which are analyzed using the same arm contrasts and Rubin procedure as in the application. The benchmark applies the corresponding Welch analysis to the generated complete outcomes, without fitting the joint model. Population targets are calculated independently by integrating over frailty, the baseline covariate, and the censoring distribution, with numerical accuracy checked by quadrature refinement (\supptabref{tab:CompletionTargets}, Supporting Information). An individual trial's contrast using complete outcomes is not treated as the population truth.

Across replications, we assess bias, RMSE, empirical standard deviation, average estimated standard error, and coverage of 95\% intervals for cumulative counts, mortality risk, and restricted mean survival. Numerical errors of the imputation estimates are assessed separately from Monte Carlo errors of the simulation summaries. Finite estimates and valid intervals provide the respective denominators for bias and coverage. Fits with diagnostic flags remain in the summaries.

\maintabref{tab:CompletionPerformance} shows small bias relative to empirical variability under both completion rules. Under continuation, interval coverage was broadly close to nominal across outcomes. Coverage for restricted mean survival was slightly lower, with the departure compatible with Monte Carlo uncertainty. Under switching of both components, estimated standard errors exceeded empirical standard deviations, and coverage was conservative across the three outcomes. The analysis of complete outcomes had coverage close to nominal. All fits completed and met the MCMC criteria. Fits with occasional posterior score flags were retained in the summaries. These findings concern the evaluated setting and matched completion rules; they do not establish conservatism for reference borrowing in general. Further details are given in \suppsecref{supp:simulation-completion} of the Supporting Information.

\begin{table}[!htbp]
\begingroup
\centering
\small
\setlength{\tabcolsep}{4pt}
\renewcommand{\arraystretch}{1.12}
\captionsetup{justification=justified,singlelinecheck=false,font=small}
\caption{Performance of treatment contrasts under matched generating and imputation assumptions.}
\label{tab:CompletionPerformance}
\begin{tabular}{@{}ll S[table-format=-1.3] *{3}{S[table-format=1.3]} S[table-format=2.1] @{\,} l@{}}
\toprule
\textbf{Rule} & \textbf{Analysis} & \multicolumn{1}{l}{\textbf{Bias}} & \multicolumn{1}{l}{\textbf{Emp. SD}} & \multicolumn{1}{l}{\textbf{Mean SE}} & \multicolumn{1}{l}{\textbf{RMSE}} & \multicolumn{2}{l}{\shortstack[l]{\textbf{Coverage, \%}\\\textbf{(MCSE)}}} \\
\midrule
\multicolumn{8}{@{}l}{\textbf{Recurrent count}}\\*
MAR & Complete & -0.021 & 0.628 & 0.615 & 0.627 & 96.4 & \mbox{(\tablenum[table-format=1.1]{0.8})} \\
MAR & MI & -0.024 & 0.682 & 0.683 & 0.682 & 96.4 & \mbox{(\tablenum[table-format=1.1]{0.8})} \\
Both switch & Complete & -0.026 & 0.642 & 0.633 & 0.642 & 96.6 & \mbox{(\tablenum[table-format=1.1]{0.8})} \\
Both switch & MI & -0.005 & 0.524 & 0.712 & 0.523 & 98.8 & \mbox{(\tablenum[table-format=1.1]{0.5})} \\
\addlinespace[5pt]
\multicolumn{8}{@{}l}{\textbf{Death risk}}\\*
MAR & Complete & 0.003 & 0.066 & 0.065 & 0.066 & 95.0 & \mbox{(\tablenum[table-format=1.1]{1.0})} \\
MAR & MI & -0.001 & 0.076 & 0.078 & 0.076 & 95.0 & \mbox{(\tablenum[table-format=1.1]{1.0})} \\
Both switch & Complete & 0.003 & 0.067 & 0.066 & 0.067 & 95.0 & \mbox{(\tablenum[table-format=1.1]{1.0})} \\
Both switch & MI & 0.001 & 0.052 & 0.076 & 0.052 & 99.6 & \mbox{(\tablenum[table-format=1.1]{0.3})} \\
\addlinespace[5pt]
\multicolumn{8}{@{}l}{\textbf{Restricted mean survival}}\\*
MAR & Complete & -0.005 & 0.183 & 0.177 & 0.182 & 94.6 & \mbox{(\tablenum[table-format=1.1]{1.0})} \\
MAR & MI & -0.001 & 0.199 & 0.195 & 0.198 & 93.6 & \mbox{(\tablenum[table-format=1.1]{1.1})} \\
Both switch & Complete & -0.005 & 0.185 & 0.179 & 0.185 & 94.2 & \mbox{(\tablenum[table-format=1.1]{1.0})} \\
Both switch & MI & -0.004 & 0.160 & 0.194 & 0.160 & 97.2 & \mbox{(\tablenum[table-format=1.1]{0.7})} \\
\bottomrule
\end{tabular}
\par\vspace{4pt}
\begin{minipage}{\linewidth}
\footnotesize\justifying\noindent\textit{Notes:} MAR retains both treatment effects after censoring; both switch removes both effects. Complete uses generated complete outcomes and a Welch interval. MI uses multiple imputation under the matching rule and Rubin pooling. Emp. SD is the empirical standard deviation of estimates; Mean SE is the average estimated standard error; RMSE is root mean squared error. Nominal coverage is 95\%; parentheses contain Monte Carlo standard errors in percentage points. Death risk is expressed as a probability and restricted mean survival in years.
\end{minipage}
\endgroup
\end{table}

\FloatBarrier

\section{Discussion}
\label{sec:discussion}

Reference-based sensitivity analysis for recurrent event burden must address both missing events and the time during which they can occur. The proposed procedure combines an established joint frailty model with separate borrowing rules for recurrence and death. It preserves observed histories and posterior participant heterogeneity, completes survival before recurrence, and reports cumulative burden together with mortality and restricted mean survival.

Separate borrowing reveals how assumptions about survival affect recurrent event burden. Removing a beneficial recurrence effect can increase counts, whereas removing a beneficial mortality effect can reduce them through shorter survival. The application illustrates how these effects can partly offset each other. Switching both components therefore need not give the least favorable estimate of the treatment effect on recurrent event burden. Reporting survival outcomes alongside recurrent counts makes this distinction explicit and avoids interpreting fewer events caused by shorter survival as a benefit.

Parameter recovery was generally satisfactory, with upward bias and undercoverage for the association coefficient under stronger association. Treatment contrasts after imputation had small bias under matched generating and imputation rules. Continuation gave coverage broadly near nominal, while switching both components produced conservative intervals, accompanied by standard errors larger than the empirical variability of the estimator. These findings characterize the evaluated settings; they do not establish general coverage or information anchoring properties \citep{Bartlett2023,Cro2019}. Integrated moments assess numerical variation introduced by imputation, and the custom sampler makes repeated fitting practical.

The interpretation rests on the model and borrowing assumptions. The underlying recurrence process and death time are conditionally independent given treatment, covariates, frailty, and model parameters, so new recurrences do not directly change mortality risk. Baseline specification, proportional treatment effects, priors, and assumptions about censoring also influence extrapolation. The simulations assess performance under the specified model and matched borrowing rules, rather than robustness to misspecification. In the application, departures in the mortality residuals, the selected trial subgroup, and the absence of documented treatment discontinuation warrant care in clinical interpretation. The framework nevertheless provides a practical way to express separate assumptions about unobserved recurrence and survival and examine their combined consequences for event burden.

\section*{Author contributions}
\ifAnonymous
Statement withheld for anonymous review.
\else
Divan Aristo Burger: conceptualization, methodology, software, formal analysis, validation, and writing.
\fi

\section*{Funding}
This research received no specific funding.

\section*{Disclosure statement}
The author declares no conflicts of interest.

\section*{Data availability}
The application uses the publicly available \texttt{hfaction} dataset distributed with the R package \texttt{rmt} \citep{RmtData}. Simulated data can be regenerated using the accompanying programs and recorded seeds.

\section*{Code availability}
\ifAnonymous
Repository details withheld for anonymous review.
\else
Programs for the application and both simulation studies are available at \url{https://github.com/DABURGER1/RBMI_Recurrent_Terminal}.
\fi

\section*{Ethics and consent}
This study uses simulated data and the publicly available HF-ACTION extract; no participants were recruited, and no new participant data were collected.

\FloatBarrier
\begingroup
\interlinepenalty=10000
\bibliographystyle{AsaReferences}
\bibliography{References}
\endgroup

\appendix
\titleformat{\section}{\normalfont\Large\bfseries}{Appendix \thesection}{1em}{}
\numberwithin{equation}{section}

\section{Posterior sampling}
\label{app:sampler}

For interval $k$, define observed exposure as $e_{ik}=\max\left\{0, \min\left(V_i, s_k\right)-s_{k-1}\right\}$. Let $n_{ik}^{R}$ count observed recurrences and let $n_{ik}^{D}$ indicate an observed death in that interval. For positive exposure, the contributions to \eqref{eq:likelihood} are proportional to Poisson probability masses with means
\begin{equation}
m_{ik}^{R}=e_{ik}\exp\left(r_k+\eta_{Ri}+b_i\right), \qquad
m_{ik}^{D}=e_{ik}\exp\left(d_k+\eta_{Di}+\alpha b_i\right).
\label{eq:poissonlikelihood}
\end{equation}
Factorials and powers of observed exposure are constant in the event parameters. Multiplying these contributions therefore recovers the likelihood for the observed histories. The mortality representation is a likelihood identity; each participant can experience at most one death. Cells with zero exposure and zero counts contribute one and are omitted. Intervals are $\left(s_{k-1}, s_k\right]$. A recurrence recorded at time zero uses the first interval's limiting intensity immediately after zero; this recording convention does not add an atom at zero to the continuous model.

For the baseline log rates, regression coefficients, $\alpha$, and frailties, the log full conditional density of an increment $z$ from the current value has the following form, up to a constant:
\begin{equation}
\ell_{\mathrm{cond}}\left(z\right)=g z-\frac{qz^2}{2}-\sum_l c_l\left\{\exp\left(v_lz\right)-1\right\}, \qquad
\ell_{\mathrm{cond}}''\left(z\right)=-q-\sum_l c_lv_l^2\exp\left(v_lz\right)<0.
\label{eq:arsconditional}
\end{equation}
Here, $l$ indexes the affected integrated intensity terms, $g$ is the coefficient of the linear term in the increment, and $q>0$ is the conditional prior precision. The coefficient $g$ combines event contributions weighted by their slopes with the linear contribution from the normal prior. The quantities $c_l\geq0$ are current integrated intensities, and $v_l$ gives their change on the logarithmic scale per unit increment. For an update of $b_i$, $g=n_i^{\mathrm{fit}}+\alpha\delta_i-\xi b_i$ and $q=\xi$, with slopes $1$ and $\alpha$ for recurrence and mortality. An update of $\alpha$ has slopes $b_i$ for mortality. All quantities on the right are evaluated before the update. Strict concavity permits adaptive rejection sampling \citep{GilksWild1992}. The sampler constructs tangent envelopes on the real line and stops with an error if its numerical checks fail, rather than truncating a conditional distribution. Frailty precision is sampled directly using conjugacy. Using the stated shape and rate prior,
\begin{equation}
\left.\xi\middle|\bm b, \Data, \theta_{-\xi}\right.
\sim\GammaDist\left(0.5+\frac{n}{2},\ 0.05+\frac{1}{2}\sum_{i=1}^{n}b_i^2\right).
\label{eq:precisionconditional}
\end{equation}
Here, $\theta_{-\xi}$ denotes all model parameters other than $\xi$.

Additional Gaussian updates move frailties and coefficients together while preserving both likelihood components. A common shift adds $z$ to each $b_i$, subtracts $z$ from each $r_k$, and subtracts $\alpha z$ from each $d_k$. For a design variable $x_i$, representing treatment $A_i$ or a component of $\bm Z_i$, a shift adds $zx_i$ to $b_i$ and subtracts $z$ and $\alpha z$ from the corresponding recurrence and mortality coefficients. The implementation uses the common direction, treatment, and the binary age covariate. To express their conditional distributions, let $\bm\vartheta$ collect the baseline log rates, regression coefficients, and frailties, holding $\alpha$ and $\xi$ fixed. Its independent normal prior has diagonal precision $\bm P$, with entries $1/25$ for baseline log rates and regression coefficients and $\xi$ for frailties. If the nonzero vector $\bm u$ specifies one of these directions, update $\bm\vartheta$ to $\bm\vartheta+z\bm u$ using
\begin{equation}
z\sim\Normal\left(-\frac{\bm u^{\mathsf T}\bm P\bm\vartheta}{\bm u^{\mathsf T}\bm P\bm u},\ \frac{1}{\bm u^{\mathsf T}\bm P\bm u}\right).
\label{eq:gaussiandirection}
\end{equation}
The likelihood is constant along the direction, so only the normal prior enters this conditional distribution. These updates improve movement between frailties and coefficients without changing the posterior target. Each sweep updates both sets of baseline and regression coefficients, then $\alpha$, the frailties, the three Gaussian directions, and $\xi$.

The application uses two independent chains with dispersed starting values and 2,000 initial warmup iterations per chain. Subsequent blocks contain 8,000 iterations per chain. The first stage uses the $\widehat R$ diagnostic described in \mainsecref{sec:computation}. Until every monitored quantity has $\widehat R\leq1.05$, diagnostics use only the latest block, and preceding blocks are classified as additional warmup. The second stage starts with the first passing block, which is retained and assessed against both the $\widehat R$ and effective sample size criteria. Additional blocks are appended as required, with diagnostics calculated from all retained draws, until every monitored quantity has $\widehat R\leq1.05$ and both bulk and tail effective sample sizes of at least 400. Monitoring includes regression and association coefficients, precision and variance, baseline log rates and cumulative baselines, every participant's frailty, and the recorded score and integrated intensity summaries.

Each stage permits at most five blocks, including the first retained block in the second stage. If the warmup criterion remains unmet, the latest block is summarized with a convergence flag. If the second stage reaches its limit, all retained blocks are summarized with the unmet criteria flagged. Extensions continue the existing parameter and random number states. No thinning is used, and every retained draw enters imputation. These diagnostics assess numerical sampling performance; they do not establish model adequacy or interval coverage.

\section{Integrated completion and numerical variance}
\label{app:completion}

Fix $\bm\omega$ and suppress the imputation index. Write $T_i^{\omega_D}$ and $M_i^{\bm\omega}$ for the completed restricted lifetime and missing count. Conditional on $\Data$ and a joint draw $\Theta$, expectations and variances use the completion law; conditioning only on $\Data$ also averages over posterior sampling. For $I_i=0$, missing count moments are zero without evaluating survival after death. The mean in \eqref{eq:expectedmissing} and the conditional variance $\psi_i^{\bm\omega}\left(\Theta\right)$ satisfy
\begin{equation}
\begin{split}
\mu_{i,\mathrm{mis}}^{\bm\omega}\left(\Theta\right)
&=\E\left\{\Lambda_{i,\mathrm{mis}}^{\omega_R}\left(T_i^{\omega_D}, \Theta\right)\middle| \Data, \Theta\right\}, \\
\psi_i^{\bm\omega}\left(\Theta\right)
&=\mu_{i,\mathrm{mis}}^{\bm\omega}\left(\Theta\right)+\Var\left\{\Lambda_{i,\mathrm{mis}}^{\omega_R}\left(T_i^{\omega_D}, \Theta\right)\middle| \Data, \Theta\right\}.
\end{split}
\label{eq:mixedpoissonvariance}
\end{equation}
These identities follow from total expectation and total variance applied to \eqref{eq:poissoncompletion}. The additional variance reflects uncertainty about the time available for recurrence and vanishes when the terminal endpoint is fixed.

For a participant requiring completion, let $\ell_{ik}=\max\left\{0, \min\left(\tau, s_k\right)-\max\left(C_i, s_{k-1}\right)\right\}$ be the available length of interval $k$, and let $\rho_{ik}^{\omega_R}$ and $h_{ik}^{\omega_D}$ be its recurrence intensity and death hazard at $\Theta$. Define $S_{ik}^{\omega_D}=\exp\left\{-\sum_{k'=1}^{k-1}h_{ik'}^{\omega_D}\ell_{ik'}\right\}$ for $k=1,\ldots,K+1$. For positive exposure, this is survival from $C_i$ to the beginning of that portion of interval $k$; $S_{i,K+1}^{\omega_D}$ is survival through $\tau$. Writing $J\left(h,\ell\right)$ for integrated survival over duration $\ell\geq0$ at constant hazard $h\geq0$ gives
\begin{equation}
\mu_{i,\mathrm{mis}}^{\bm\omega}\left(\Theta\right)=I_i\sum_{k=1}^K \rho_{ik}^{\omega_R}S_{ik}^{\omega_D}J\left(h_{ik}^{\omega_D}, \ell_{ik}\right), \qquad
J\left(h, \ell\right)=
\begin{cases}
\left\{1-\exp\left(-h\ell\right)\right\}/h, &h>0, \\
\ell, &h=0.
\end{cases}
\label{eq:piecewisemoment}
\end{equation}
Zero lengths contribute nothing, and $S_{i1}^{\omega_D}=1$. For $I_i=1$, omitting $\rho_{ik}^{\omega_R}$ from the sum and adding $C_i$ gives the expected restricted lifetime; $1-S_{i,K+1}^{\omega_D}$ gives death risk by $\tau$. For $I_i=0$, the known restricted lifetime and death indicator are retained.

Let $\mathcal G_M$ contain $\Data$, all retained joint draws, their number $M$, and the sampling and retention decisions made before completion. Conditional on $\mathcal G_M$, completions are independent across participants and imputations within a scenario, even when posterior draws are correlated. Thus,
\begin{equation}
\begin{split}
\E\left(\widehat\Delta_M^{\bm\omega}\middle| \mathcal G_M\right)
&=\widehat\Delta_{M, \mathrm{int}}^{\bm\omega}, \\
\Var\left(\widehat\Delta_M^{\bm\omega}\middle| \mathcal G_M\right)
&=\frac{1}{M^2}\sum_{m=1}^M\sum_i w_i^2\psi_i^{\bm\omega}\left(\Theta^{\left(m\right)}\right).
\end{split}
\label{eq:removedvariance}
\end{equation}
With finite second moments, total variance gives
\begin{equation}
\Var\left(\widehat\Delta_M^{\bm\omega}\middle| \Data\right)
=\Var\left(\widehat\Delta_{M, \mathrm{int}}^{\bm\omega}\middle| \Data\right)
+\E\left\{\frac{1}{M^2}\sum_m\sum_i w_i^2\psi_i^{\bm\omega}\left(\Theta^{\left(m\right)}\right)\middle| \Data\right\}.
\label{eq:rbvariance}
\end{equation}
This Rao-Blackwell reduction removes completion noise for a fixed dataset while retaining variation from posterior sampling \citep{CasellaRobert1996}. It allows correlated draws and a retained sample size chosen before completion. Shared uniforms across scenarios preserve each scenario's marginal completion law. Further variance calculations are given in \suppsecref{supp:completion-details} of the Supporting Information.

If the retained chains are extended indefinitely, are ergodic with invariant distribution $\pi\left(\Theta\middle|\Data\right)$, and missing counts have finite posterior predictive first moments, both estimators converge almost surely to
\begin{equation}
\widehat\Delta_{\infty}^{\bm\omega}\left(\Data\right)
=\sum_i w_i\left[y_i^{\mathrm{obs}}+
\E_{\pi}\left\{\mu_{i,\mathrm{mis}}^{\bm\omega}\left(\Theta\right)\middle| \Data\right\}\right].
\label{eq:limitingfunctional}
\end{equation}
Here, $\E_{\pi}$ integrates over the joint posterior. Stopping diagnostics assess finite computation and do not establish this limiting result. When all target outcomes are observed, completion variances vanish, while the contrast between arm means still varies across repeated datasets. These numerical variance calculations therefore do not replace Rubin's variance.

\section{Directions under separate borrowing rules}
\label{app:ordering}

Fix $\Data$ and $\Theta$, and consider a participant in the active arm who requires completion. Define the cumulative death hazard under assigned treatment after censoring as $G_i\left(t\right)=\int_{C_i}^{t}h_i^{D, 0}\left(u\middle| \Theta\right)\,\mathrm du$. The conditional mean of the missing count can be written
\begin{equation}
\mu_{i,\mathrm{mis}}^{\bm\omega}\left(\Theta\right)
=\int_{C_i}^{\tau}\lambda_i^{R, 0}\left(t\middle| \Theta\right)
\exp\left\{-\omega_R\beta_R-\exp\left(-\omega_D\beta_D\right)G_i\left(t\right)\right\}\,\mathrm dt.
\label{eq:jointmoment}
\end{equation}
This representation separates recurrence scaling from the change in survival exposure.

\begin{proposition}
For fixed finite rates on a finite horizon, let $G_i^{\omega_D}\left(t\right)=\exp\left(-\omega_D\beta_D\right)G_i\left(t\right)$. Then
\begin{equation}
\begin{split}
\frac{\partial\mu_{i,\mathrm{mis}}^{\bm\omega}}{\partial\omega_R}
&=-\beta_R\mu_{i,\mathrm{mis}}^{\bm\omega}, \\
\frac{\partial\mu_{i,\mathrm{mis}}^{\bm\omega}}{\partial\omega_D}
&=\beta_D\int_{C_i}^{\tau}\lambda_i^{R, \omega_R}\left(t\middle| \Theta\right)
S_i^{\omega_D}\left(t\middle| C_i, \Theta\right)G_i^{\omega_D}\left(t\right)\,\mathrm dt.
\end{split}
\label{eq:weightderivatives}
\end{equation}
Consequently, if $\beta_R\leq0$, the mean is nondecreasing in $\omega_R$ for fixed $\omega_D$. If $\beta_D\leq0$, it is nonincreasing in $\omega_D$ for fixed $\omega_R$. Completion laws in the reference arm do not depend on either weight.
\end{proposition}

\begin{proof}
Differentiate \eqref{eq:jointmoment} under the integral, justified by finite piecewise rates on a finite horizon. The recurrence factor gives the first derivative; the survival derivative is $\beta_DG_i^{\omega_D}\left(t\right)S_i^{\omega_D}\left(t\middle| C_i, \Theta\right)$. Nonnegative integrands establish the signs, and both treatment terms vanish for $A_i=0$.
\end{proof}

These directions extend to coupled integer completions. At a fixed mortality weight, increasing recurrence intensity cannot decrease the Poisson quantile evaluated at a common uniform. With $\beta_D\leq0$, increasing mortality borrowing weakly shortens the endpoint obtained from a common exponential draw. At fixed recurrence weight, its integrated intensity and Poisson quantile then weakly decrease. These conditional ordering statements do not establish an ordering of inferential intervals.

For the same participant, the survival companions have the following derivatives, with the imputation index suppressed as in \appref{app:completion}:
\begin{equation}
\begin{split}
\frac{\partial}{\partial\omega_D}\Pr_{\bm\omega}\left(D_i\leq\tau\middle| \Data, \Theta\right)
&=-\beta_DG_i^{\omega_D}\left(\tau\right)S_i^{\omega_D}\left(\tau\middle| C_i, \Theta\right), \\
\frac{\partial}{\partial\omega_D}\E_{\bm\omega}\left(T_i^{\omega_D}\middle| \Data, \Theta\right)
&=\beta_D\int_{C_i}^{\tau}G_i^{\omega_D}\left(t\right)S_i^{\omega_D}\left(t\middle| C_i, \Theta\right)\,\mathrm dt.
\end{split}
\label{eq:survivalderivatives}
\end{equation}
When both coefficients are negative, the count derivatives have opposing signs. Along $\left(\omega_R, \omega_D\right)=\left(u, u\right)$ for $u\in\left[0, 1\right]$, their sum has no general sign, so joint borrowing can increase or decrease the expected missing count relative to continuation under assigned treatment. Nevertheless, at a fixed joint draw with these coefficient signs, switching both components gives an expected missing count no greater than switching recurrence alone and no smaller than switching mortality alone. These conclusions are conditional on the joint draw; a negative posterior mean for a treatment coefficient alone does not establish the corresponding ordering after averaging over posterior draws. Mortality borrowing has no effect on the completed outcomes when $\beta_D=0$ or the target survival endpoint is known and preserved. These limiting cases provide simple checks that the imputation code follows the specified borrowing rules.

\section{Pooling with adjustment for small samples}
\label{app:pooling}

Use the notation of \mainsecref{sec:uncertainty} for the selected scalar endpoint, fixing a scenario and suppressing its weight indices. Define the arm contributions $W_{am}=s_{am}^2/n_a$ and their averages $\overline W_a=M^{-1}\sum_m W_{am}$. Since $\overline U=\overline W_1+\overline W_0$, the implementation calculates
\begin{equation}
\nu_{\mathrm{com}}=
\frac{\overline U^2}{\overline W_1^2/\left(n_1-1\right)+\overline W_0^2/\left(n_0-1\right)}, \qquad
f_{\mathrm{MI}}=\frac{\left(1+M^{-1}\right)B}{U_{\mathrm{tot}}}.
\label{eq:welch}
\end{equation}
Here, $\nu_{\mathrm{com}}$ is a Welch approximation \citep{Welch1947} calculated from the average variance contribution of each arm. We use this value as the degrees of freedom for complete outcomes in the Barnard-Rubin adjustment. It is not the average of the degrees of freedom calculated separately in each completed dataset. The quantity $f_{\mathrm{MI}}$ is the proportion of $U_{\mathrm{tot}}$ attributable to the adjusted variance between imputations. It is not the outcome fraction imputed. The Barnard-Rubin calculation is
\begin{equation}
\nu_{\mathrm{old}}=\frac{M-1}{f_{\mathrm{MI}}^2}, \qquad
\nu_{\mathrm{obs}}=\frac{\nu_{\mathrm{com}}\left(\nu_{\mathrm{com}}+1\right)}{\nu_{\mathrm{com}}+3}\left(1-f_{\mathrm{MI}}\right), \qquad
\nu=\left(\nu_{\mathrm{old}}^{-1}+\nu_{\mathrm{obs}}^{-1}\right)^{-1}.
\label{eq:barnardrubin}
\end{equation}
Here, $\nu_{\mathrm{old}}$ is Rubin's original degrees of freedom, and $\nu_{\mathrm{obs}}$ adjusts for the information in the observed data using $\nu_{\mathrm{com}}$. When $f_{\mathrm{MI}}=0$, $\nu_{\mathrm{old}}=\infty$. When all target outcomes are observed, the implementation instead sets $\nu=\nu_{\mathrm{com}}$ and checks that $B=0$. Intervals are unavailable if their variance or degrees of freedom cannot be computed, or if the resulting total variance or degrees of freedom is nonpositive or nonfinite. These formulas retain the conventional use of $M$ despite dependence between successive MCMC imputations. Their numerical conventions do not establish the validity of Rubin pooling under repeated sampling with reference borrowing.

\FloatBarrier
\label{LastMainPage}
\StartSupplementaryMaterial
\fancyfoot[R]{\small Page \thepage\ of \pageref*{LastPage}}

\section{Model assessment and numerical checks}
\label{supp:model-diagnostics}

\begin{figure}[!htbp]
\centering
\includegraphics[width=\textwidth, height=0.73\textheight, keepaspectratio]{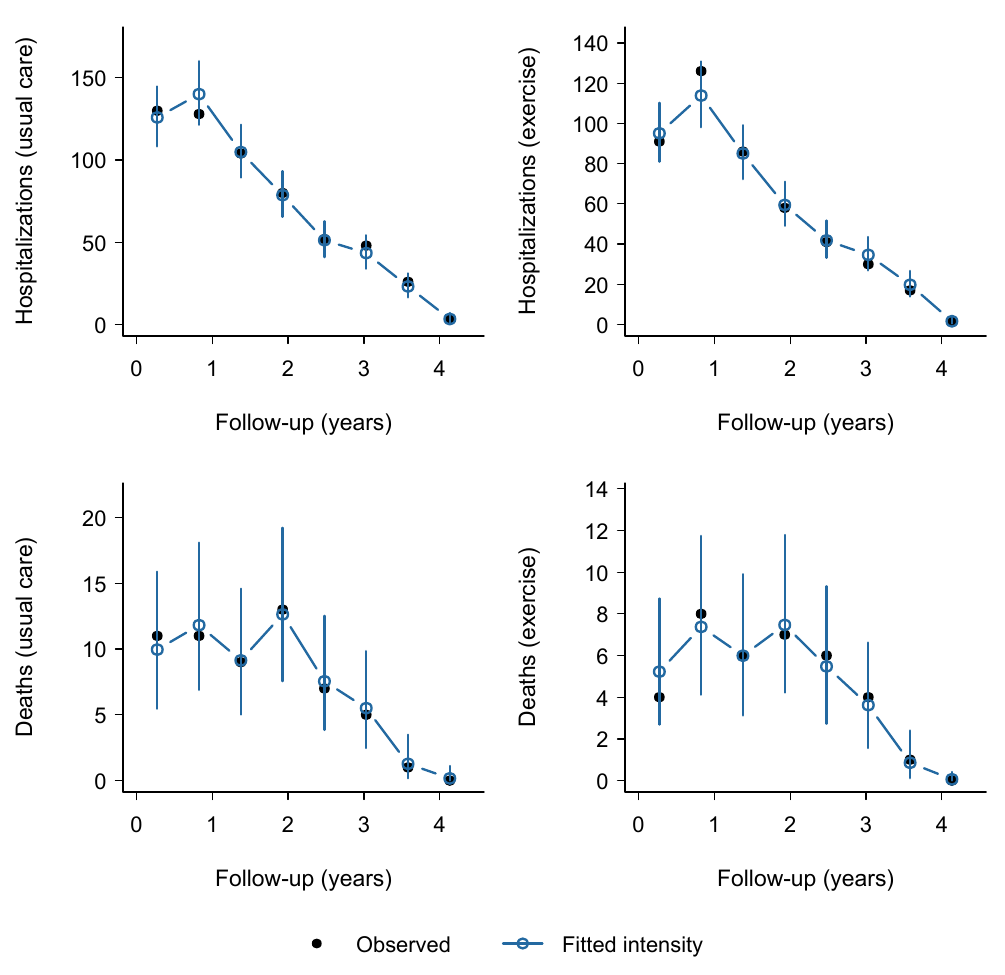}
\caption{Observed events and fitted integrated intensities over observed follow-up. Hospitalizations are shown in the upper row and deaths in the lower row, with usual care on the left and exercise on the right. Filled points are observed totals, open points are posterior means, and bars are central 95\% credible intervals for integrated intensity. Death integrals are compensators over observed exposure.}
\label{fig:SuppModelObservedFit}
\end{figure}

\begin{figure}[p]
\centering
\includegraphics[width=\textwidth, height=0.73\textheight, keepaspectratio]{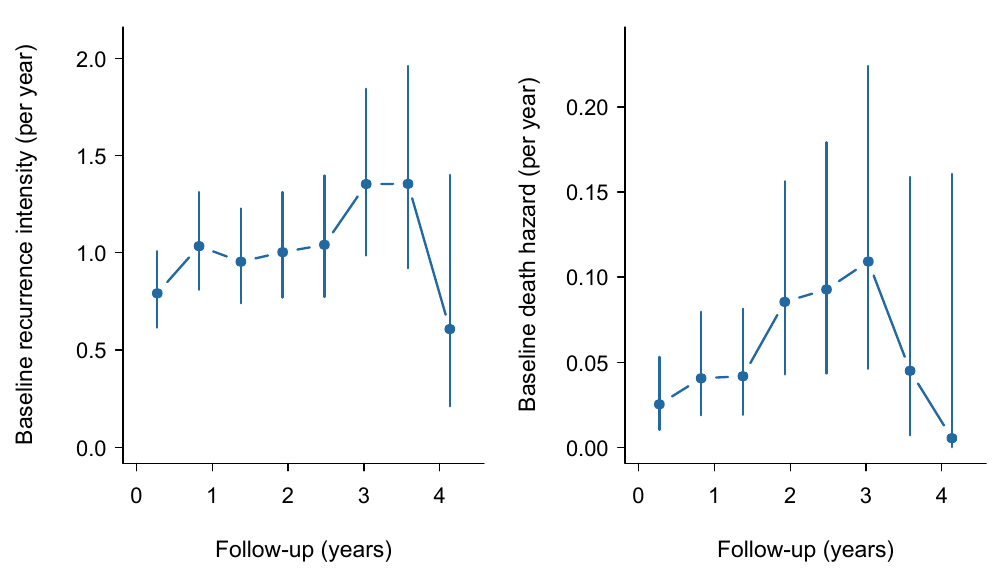}
\caption{Conditional baseline recurrence intensity (left) and death hazard (right). Points at interval midpoints are posterior medians and bars are central 95\% credible intervals. Connecting lines guide the eye; the fitted rates are constant within each interval. Baselines are evaluated in the usual care group for age below 60 years and zero log frailty.}
\label{fig:SuppModelBaselineHazards}
\end{figure}

\suppfigref{fig:SuppModelObservedFit} compares observed totals with posterior integrated intensities summed over actual exposure by arm and interval; \suppfigref{fig:SuppModelBaselineHazards} shows the conditional baselines. Death integrals are compensators over observed exposure, not predicted counts of replicated deaths. Agreement of aggregate totals alone does not establish model adequacy.

\begin{figure}[p]
\centering
\includegraphics[width=\textwidth, height=0.73\textheight, keepaspectratio]{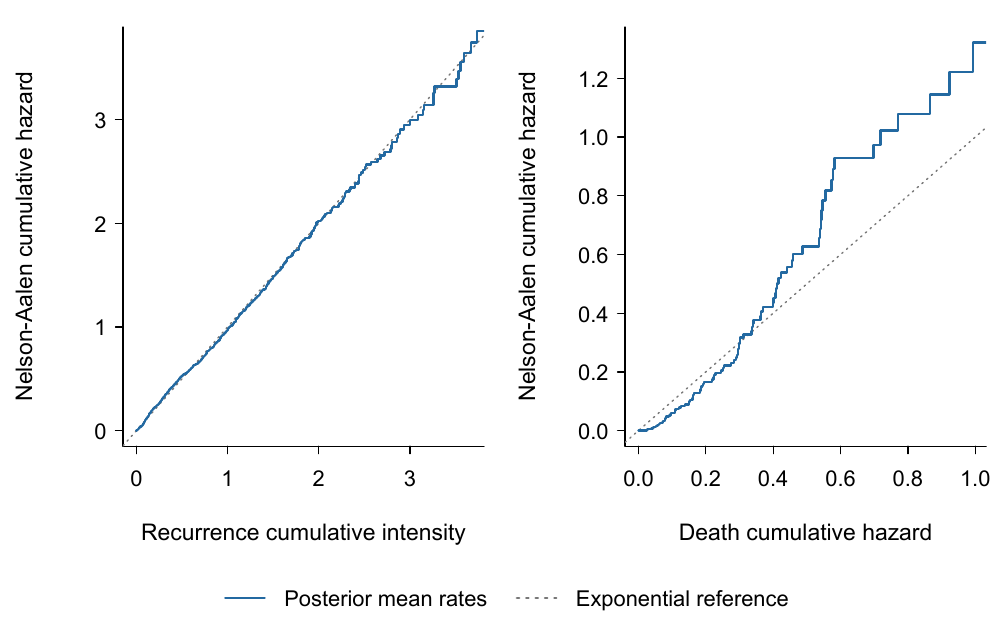}
\caption{Cox-Snell curves for recurrence gaps (left) and death (right), using posterior mean conditional rates. The dotted identity line is the exponential reference. Curves are restricted to event times with at least ten observations at risk. These descriptive checks reuse participant frailties and parameters estimated from the same histories.}
\label{fig:SuppModelCoxSnell}
\end{figure}

\suppfigref{fig:SuppModelCoxSnell} shows Cox-Snell curves based on posterior mean conditional rates. A death residual is the cumulative death hazard through the observation endpoint, with its recorded death indicator. A recurrence residual integrates the recurrence intensity over the gap from the preceding hospitalization, or from randomization for the first gap. Gaps ending in hospitalization are events; final gaps ending at death or censoring are censored. Gaps of zero length are excluded from these plots, but their records remain in the likelihood.

Nelson-Aalen cumulative hazards of the residuals are compared with the identity line, the reference for an exponential distribution with mean one. Curves end at the last residual event time with at least ten observations at risk. The recurrence curve is close to the reference, whereas the death curve departs from it. These descriptive checks reuse participant effects and parameters estimated from the same histories.

Numerical checks found no sampler or diagnostic flags. Reconstructed integrated intensities agreed with those stored by the sampler to numerical precision. For a scalar component $\zeta$ of $\Theta$, the posterior score described in \mainsecref{sec:application} is $\partial\log\pi\left(\Theta\middle|\Data\right)/\partial\zeta$, including the prior contribution. Its posterior expectation is zero when the density vanishes at the integration boundaries, and differentiation and integration are valid. Mean scores for regression coefficients and $\alpha$ were within three MCSEs of zero. These checks concern posterior computation rather than assumptions about unobserved outcomes.

\FloatBarrier
\section{Numerical application results}
\label{supp:application-results}

\supptabref{tab:HfHospitalizations} gives the hospitalization estimates shown in \mainfigref{fig:HfSensitivity}; \supptabref{tab:HfSurvival} gives the companion survival estimates shown in \mainfigref{fig:HfSurvivalSensitivity}. Both tables report contrasts between exercise and usual care through two years.

\supptabref{tab:HfModelParameters} reports posterior means and 95\% credible intervals for the regression coefficients, shared frailty parameters, and baseline log rates.

\begin{table}[!htbp]
\begingroup
\centering
\small
\setlength{\tabcolsep}{4pt}
\renewcommand{\arraystretch}{1.12}
\captionsetup{justification=justified,singlelinecheck=false,font=small}
\caption{Mean hospitalization counts through 2 years under sensitivity assumptions after censoring.}
\label{tab:HfHospitalizations}
\begin{tabular}{@{}l S[table-format=1.3] S[table-format=1.3] S[table-format=-1.3] S[table-format=1.3] r@{,\,}r@{}}
\toprule
\textbf{Assumption} & \multicolumn{1}{l}{\textbf{Usual care}} & \multicolumn{1}{l}{\textbf{Exercise}} & \multicolumn{1}{l}{\textbf{Difference}} & \multicolumn{1}{l}{\textbf{SE}} & \multicolumn{2}{l@{}}{\textbf{95\% CI}} \\
\midrule
Assigned treatment & 2.055 & 1.809 & -0.246 & 0.254 & \mbox{(\tablenum[table-format=-1.3]{-0.746}} & \mbox{\tablenum[table-format=1.3]{0.254})} \\
Hospitalization switch & 2.055 & 1.865 & -0.190 & 0.259 & \mbox{(\tablenum[table-format=-1.3]{-0.700}} & \mbox{\tablenum[table-format=1.3]{0.320})} \\
Mortality switch & 2.055 & 1.801 & -0.254 & 0.254 & \mbox{(\tablenum[table-format=-1.3]{-0.752}} & \mbox{\tablenum[table-format=1.3]{0.245})} \\
Both switch & 2.055 & 1.854 & -0.201 & 0.258 & \mbox{(\tablenum[table-format=-1.3]{-0.708}} & \mbox{\tablenum[table-format=1.3]{0.306})} \\
\bottomrule
\end{tabular}
\par\vspace{4pt}
\begin{minipage}{\linewidth}
\footnotesize\justifying\noindent\textit{Notes:} Differences are exercise minus usual care. Counts accumulate before death or the horizon, with all participants retained in the denominator. Assigned treatment retains both treatment components after censoring. Other scenarios remove the hospitalization component, the mortality component, or both; see \maintabref{tab:HfScenarios}. The participant's covariates and shared frailty are retained. Results use 16,000 imputations per scenario. SE denotes the Rubin standard error, and CI denotes the corresponding confidence interval, using the Welch approximation and Barnard-Rubin adjustment in \mainsecref{sec:uncertainty} and \appref{app:pooling}. These are hypothetical assumptions after recorded censoring, not analyses of documented treatment discontinuation. Numerical precision is reported separately from repeated sampling coverage.
\end{minipage}
\endgroup
\end{table}

\begin{table}[!htbp]
\begingroup
\centering
\small
\setlength{\tabcolsep}{4pt}
\renewcommand{\arraystretch}{1.12}
\captionsetup{justification=justified,singlelinecheck=false,font=small}
\caption{Survival outcomes through 2 years under each borrowing assumption.}
\label{tab:HfSurvival}
\begin{tabular}{@{}l S[table-format=3.1] S[table-format=3.1] S[table-format=-2.1] S[table-format=2.1] r@{,\,}r@{}}
\toprule
\textbf{Assumption} & \multicolumn{1}{l}{\textbf{Usual care}} & \multicolumn{1}{l}{\textbf{Exercise}} & \multicolumn{1}{l}{\textbf{Difference}} & \multicolumn{1}{l}{\textbf{SE}} & \multicolumn{2}{l@{}}{\textbf{95\% CI}} \\
\midrule
\multicolumn{7}{@{}l}{\textit{Death risk (\%)}} \\
Assigned treatment & 20.5 & 12.6 & -7.8 & 3.7 & \mbox{(\tablenum[table-format=-2.1]{-15.2}} & \mbox{\tablenum[table-format=-1.1]{-0.5})} \\
Hospitalization switch & 20.5 & 12.6 & -7.8 & 3.7 & \mbox{(\tablenum[table-format=-2.1]{-15.2}} & \mbox{\tablenum[table-format=-1.1]{-0.5})} \\
Mortality switch & 20.5 & 13.6 & -6.8 & 3.8 & \mbox{(\tablenum[table-format=-2.1]{-14.4}} & \mbox{\tablenum[table-format=1.1]{0.7})} \\
Both switch & 20.5 & 13.6 & -6.8 & 3.8 & \mbox{(\tablenum[table-format=-2.1]{-14.4}} & \mbox{\tablenum[table-format=1.1]{0.7})} \\
\addlinespace
\multicolumn{7}{@{}l}{\textit{Restricted mean survival (days)}} \\
Assigned treatment & 663.8 & 692.2 & 28.4 & 14.4 & \mbox{(\tablenum[table-format=1.1]{0.2}} & \mbox{\tablenum[table-format=2.1]{56.6})} \\
Hospitalization switch & 663.8 & 692.2 & 28.4 & 14.4 & \mbox{(\tablenum[table-format=1.1]{0.2}} & \mbox{\tablenum[table-format=2.1]{56.6})} \\
Mortality switch & 663.8 & 691.0 & 27.2 & 14.4 & \mbox{(\tablenum[table-format=-1.1]{-1.1}} & \mbox{\tablenum[table-format=2.1]{55.6})} \\
Both switch & 663.8 & 691.0 & 27.2 & 14.4 & \mbox{(\tablenum[table-format=-1.1]{-1.1}} & \mbox{\tablenum[table-format=2.1]{55.6})} \\
\bottomrule
\end{tabular}
\par\vspace{4pt}
\begin{minipage}{\linewidth}
\footnotesize\justifying\noindent\textit{Notes:} Differences are exercise minus usual care. Differences in death risk are expressed in percentage points; restricted mean survival differences are days, using 365.25 days per year. Scenarios with the same mortality borrowing weight use identical survival completions. Hospitalization borrowing does not alter the death hazard conditional on the shared frailty. Shorter survival can reduce hospitalization counts, so the two outcomes should be interpreted together. Intervals use the same Rubin procedure as \maintabref{tab:HfHospitalizations}.
\end{minipage}
\endgroup
\end{table}

\begin{table}[!htbp]
\begingroup
\centering
\small
\setlength{\tabcolsep}{4pt}
\renewcommand{\arraystretch}{1.12}
\captionsetup{justification=justified,singlelinecheck=false,font=small}
\caption{Posterior estimates for the joint recurrence and mortality model fitted to HF-ACTION.}
\label{tab:HfModelParameters}
\begin{tabular}{@{}l l S[table-format=-1.3] S[table-format=-2.3,table-space-text-pre={(},table-align-text-pre=false]@{,\,}S[table-format=-1.3,table-space-text-post={)},table-align-text-post=false]@{}}
\toprule
\textbf{Parameter} & \textbf{Symbol} & \multicolumn{1}{c}{\textbf{Posterior mean}} & \multicolumn{2}{c@{}}{\textbf{95\% credible interval}} \\
\midrule
\multicolumn{5}{@{}l}{\textbf{Recurrence coefficients}}\\*
Treatment & $\beta_R$ & -0.330 & {(}-0.590 & -0.071{)} \\
Age 60 years or older & $\gamma_R$ & -0.322 & {(}-0.589 & -0.060{)} \\
\addlinespace[4pt]
\multicolumn{5}{@{}l}{\textbf{Mortality coefficients}}\\*
Treatment & $\beta_D$ & -0.621 & {(}-1.179 & -0.067{)} \\
Age 60 years or older & $\gamma_D$ & 0.335 & {(}-0.217 & 0.884{)} \\
\addlinespace[4pt]
\multicolumn{5}{@{}l}{\textbf{Shared frailty}}\\*
Association & $\alpha$ & 1.486 & {(}1.125 & 1.891{)} \\
Variance & $\sigma^2$ & 1.129 & {(}0.880 & 1.427{)} \\
Precision & $\xi$ & 0.899 & {(}0.701 & 1.136{)} \\
\addlinespace[4pt]
\multicolumn{5}{@{}l}{\textbf{Baseline log recurrence intensities}}\\*
Interval 1: $\left(0.000,\,0.551\right]$ & $r_{1}$ & -0.235 & {(}-0.487 & 0.008{)} \\
Interval 2: $\left(0.551,\,1.102\right]$ & $r_{2}$ & 0.031 & {(}-0.212 & 0.271{)} \\
Interval 3: $\left(1.102,\,1.653\right]$ & $r_{3}$ & -0.048 & {(}-0.301 & 0.205{)} \\
Interval 4: $\left(1.653,\,2.204\right]$ & $r_{4}$ & 0.003 & {(}-0.262 & 0.271{)} \\
Interval 5: $\left(2.204,\,2.755\right]$ & $r_{5}$ & 0.039 & {(}-0.258 & 0.334{)} \\
Interval 6: $\left(2.755,\,3.306\right]$ & $r_{6}$ & 0.301 & {(}-0.015 & 0.611{)} \\
Interval 7: $\left(3.306,\,3.857\right]$ & $r_{7}$ & 0.302 & {(}-0.084 & 0.673{)} \\
Interval 8: $\left(3.857,\,4.408\right]$ & $r_{8}$ & -0.530 & {(}-1.560 & 0.336{)} \\
\addlinespace[4pt]
\multicolumn{5}{@{}l}{\textbf{Baseline log mortality hazards}}\\*
Interval 1: $\left(0.000,\,0.551\right]$ & $d_{1}$ & -3.700 & {(}-4.583 & -2.936{)} \\
Interval 2: $\left(0.551,\,1.102\right]$ & $d_{2}$ & -3.221 & {(}-3.978 & -2.531{)} \\
Interval 3: $\left(1.102,\,1.653\right]$ & $d_{3}$ & -3.191 & {(}-3.960 & -2.508{)} \\
Interval 4: $\left(1.653,\,2.204\right]$ & $d_{4}$ & -2.473 & {(}-3.152 & -1.856{)} \\
Interval 5: $\left(2.204,\,2.755\right]$ & $d_{5}$ & -2.392 & {(}-3.139 & -1.719{)} \\
Interval 6: $\left(2.755,\,3.306\right]$ & $d_{6}$ & -2.234 & {(}-3.077 & -1.496{)} \\
Interval 7: $\left(3.306,\,3.857\right]$ & $d_{7}$ & -3.179 & {(}-4.963 & -1.840{)} \\
Interval 8: $\left(3.857,\,4.408\right]$ & $d_{8}$ & -5.741 & {(}-12.281 & -1.828{)} \\
\bottomrule
\end{tabular}
\par\vspace{4pt}
\begin{minipage}{\linewidth}
\footnotesize\justifying
\noindent\textit{Notes:} Estimates are posterior means; intervals are the 2.5th and 97.5th percentiles using all retained draws after warmup. Treatment compares exercise with usual care; age compares participants aged 60 years or older with younger participants. Regression coefficients and baseline parameters are on the log intensity or log hazard scale. Baseline intervals are in years from randomization, with endpoints rounded to three decimal places; baselines refer to usual care, age below 60, and zero log frailty. The variance $\sigma^2$ and precision $\xi=\sigma^{-2}$ are each summarized from their own draws. The association parameter $\alpha$ is the loading of shared log frailty in the mortality model.
\end{minipage}
\endgroup
\end{table}

\FloatBarrier
\section{Amounts imputed and numerical precision}
\label{supp:imputation-diagnostics}

\supptabref{tab:HfBurden} reports additions after censoring, averaged over all imputations. \supptabref{tab:HfNumericalPrecision} compares sampled and integrated hospitalization contrasts and reports MCSEs accounting for dependence within chains. These errors were small relative to the Rubin standard errors in \supptabref{tab:HfHospitalizations}. Paired comparisons supported agreement between sampled and integrated estimates, and contrasts and standard errors were stable when using the first half of each retained chain. These checks quantify numerical precision for the observed dataset, rather than coverage across repeated samples.

\begin{table}[!htbp]
\begingroup
\centering
\small
\setlength{\tabcolsep}{4pt}
\renewcommand{\arraystretch}{1.12}
\captionsetup{justification=justified,singlelinecheck=false,font=small}
\caption{Amount imputed after censoring through 2 years.}
\label{tab:HfBurden}
\begin{tabular}{@{}ll S[table-format=2.0] S[table-format=2.2] S[table-format=2.1] S[table-format=1.2]@{}}
\toprule
 & 
 & \multicolumn{1}{l}{\textbf{Participants}}
 & \multicolumn{1}{l}{\textbf{Hospitalizations}}
 & \multicolumn{1}{l}{\textbf{Imputed}}
 & \multicolumn{1}{l@{}}{\textbf{Deaths}} \\
\textbf{Assumption} & \textbf{Arm}
 & \multicolumn{1}{l}{\textbf{requiring MI}}
 & \multicolumn{1}{l}{\textbf{added}}
 & \multicolumn{1}{l}{\textbf{fraction (\%)}}
 & \multicolumn{1}{l@{}}{\textbf{added}} \\
\midrule
Assigned treatment & Usual care & 50 & 28.16 & 6.2 & 3.20 \\
Assigned treatment & Exercise & 60 & 28.84 & 7.8 & 2.89 \\
Hospitalization switch & Usual care & 50 & 28.16 & 6.2 & 3.20 \\
Hospitalization switch & Exercise & 60 & 40.34 & 10.6 & 2.89 \\
Mortality switch & Usual care & 50 & 28.16 & 6.2 & 3.20 \\
Mortality switch & Exercise & 60 & 27.30 & 7.4 & 4.93 \\
Both switch & Usual care & 50 & 28.16 & 6.2 & 3.20 \\
Both switch & Exercise & 60 & 38.10 & 10.0 & 4.93 \\
\bottomrule
\end{tabular}
\par\vspace{4pt}
\begin{minipage}{\linewidth}
\footnotesize\justifying\noindent\textit{Notes:} Added hospitalizations and deaths are totals averaged over imputations. The imputed hospitalization fraction is the mean number added divided by the mean completed total in that arm. Death completions are shared only within the same mortality borrowing rule. MI denotes multiple imputation.
\end{minipage}
\endgroup
\end{table}

\begin{table}[!htbp]
\begingroup
\centering
\small
\setlength{\tabcolsep}{4pt}
\renewcommand{\arraystretch}{1.12}
\captionsetup{justification=justified,singlelinecheck=false,font=small}
\caption{Numerical precision of hospitalization contrasts.}
\label{tab:HfNumericalPrecision}
\begin{tabular}{@{}l S[table-format=-1.4] S[table-format=-1.4] S[table-format=-1.4] S[table-format=-1.4] S[table-format=-1.4] S[table-format=-1.4]@{}}
\toprule
 & \multicolumn{1}{l}{\textbf{MI}}
 & \multicolumn{1}{l}{\textbf{Integrated}}
 & \multicolumn{1}{l}{\textbf{MCSE}}
 & \multicolumn{1}{l}{\textbf{MCSE}}
 & \multicolumn{1}{l}{\textbf{MI minus}}
 & \multicolumn{1}{l@{}}{\textbf{MCSE of}} \\
\textbf{Assumption}
 & \multicolumn{1}{l}{\textbf{estimate}}
 & \multicolumn{1}{l}{\textbf{estimate}}
 & \multicolumn{1}{l}{\textbf{of MI}}
 & \multicolumn{1}{l}{\textbf{integrated}}
 & \multicolumn{1}{l}{\textbf{integrated}}
 & \multicolumn{1}{l@{}}{\textbf{difference}} \\
\midrule
Assigned treatment & -0.2461 & -0.2457 & 0.0004 & 0.0002 & -0.0004 & 0.0003 \\
Hospitalization switch & -0.1900 & -0.1895 & 0.0005 & 0.0003 & -0.0005 & 0.0003 \\
Mortality switch & -0.2536 & -0.2532 & 0.0004 & 0.0002 & -0.0004 & 0.0003 \\
Both switch & -0.2009 & -0.2005 & 0.0004 & 0.0003 & -0.0004 & 0.0003 \\
\bottomrule
\end{tabular}
\par\vspace{4pt}
\begin{minipage}{\linewidth}
\footnotesize\justifying\noindent\textit{Notes:} Monte Carlo standard errors (MCSEs) use the retained chains and account for serial dependence. Integration removes the random death and count completions at each posterior draw. These errors concern numerical precision and are distinct from the Rubin standard errors. Every retained draw is used.
\end{minipage}
\endgroup
\end{table}

\section{Simulation settings and additional results}
\label{supp:simulation}

\subsection{Generating mechanisms and computation}
\label{supp:simulation-design}

\supptabref{tab:SimulationDesign} gives the settings for both studies. The binary covariate is the sole component of $\bm Z_i$, so $\gamma_R$ and $\gamma_D$ are scalar coefficients. Covariates, Gaussian frailties, and potential censoring times are generated independently. Study~1 retains assigned treatment throughout follow-up. Study~2 changes the conditional treatment contributions after censoring under the generating rule. Its population targets therefore average over the censoring distribution as well as covariates, frailty, and event outcomes.

\begin{table}[!htbp]
\begingroup
\centering
\small
\setlength{\tabcolsep}{4pt}
\renewcommand{\arraystretch}{1.12}
\captionsetup{justification=justified,singlelinecheck=false,font=small}
\caption{Generating settings for the two simulation studies.}
\label{tab:SimulationDesign}
\begin{tabular}{@{}p{6.2cm}p{9.1cm}@{}}
\toprule
\textbf{Setting} & \textbf{Value} \\
\midrule
Study 1 sample size and association & $n\in\left\{200, 300\right\}$ crossed with $\alpha\in\left\{0.5, 0.9\right\}$ \\
Study 2 sample size and association & $n=200$, $\alpha=0.5$ \\
Allocation & Equal numbers in the active and reference arms \\
Binary covariate prevalence & $0.5$ \\
Gaussian log frailty variance & $\sigma^2=1$ \\
Recurrence coefficients & $\beta_R=\log\left(0.75\right)$, $\gamma_R=\log\left(1.25\right)$ \\
Mortality coefficients & $\beta_D=\log\left(0.70\right)$, $\gamma_D=\log\left(1.50\right)$ \\
Horizon (years) & $4.5$ \\
Exponential censoring rate (per year) & $0.17$ \\
Baseline cutpoints (years) & $0,\ 1.125,\ 2.250,\ 3.375,\ 4.500$ \\
Baseline recurrence intensities (per year) & $0.510,\ 0.565,\ 0.610,\ 0.650$ \\
Baseline mortality hazards (per year) & $0.0575,\ 0.0675,\ 0.0775,\ 0.0875$ \\
Baseline evaluation times in Study 1 (years) & $2$ and $4.5$ \\
Study 2 generating and imputation rules & MAR: $\bm\omega=\left(0, 0\right)$; both switch: $\bm\omega=\left(1, 1\right)$ \\
\bottomrule
\end{tabular}
\TableNote{Baseline rates are listed in interval order and apply in the reference arm with covariate and log frailty both zero. Generating values are fixed within a setting. All coefficients, baseline log rates, the association coefficient, and frailty precision are estimated; generating values are not supplied to the fitted model. All times are measured from randomization.}
\endgroup
\end{table}

Both studies use the priors in \mainsecref{sec:model} and the sampling policy in \appref{app:sampler}. Every retained draw supplies one imputation per rule in Study~2. Sampling extensions in Study~1 occurred only under stronger association; none reached the permitted limit.

\subsection{Study 1: cumulative baseline recovery}
\label{supp:simulation-recovery}

\supptabref{tab:CumulativeBaselineRecovery} complements the parameter results in \maintabref{tab:ParameterRecovery}. Cumulative recurrence intensity estimates showed positive bias that diminished at the larger sample size. Bias in the cumulative mortality hazard was smaller, and average posterior standard deviations were generally close to empirical standard deviations for both baselines. Coverage was broadly close to nominal, with some modest undercoverage. These are conditional baseline quantities at zero log frailty, not population mean cumulative event counts or marginal mortality hazards.

\begin{table}[!htbp]
\begingroup
\centering
\small
\setlength{\tabcolsep}{4pt}
\renewcommand{\arraystretch}{1.08}
\captionsetup{justification=justified,singlelinecheck=false,font=small}
\caption{Recovery of cumulative baseline intensity and hazard using the custom Gibbs sampler.}
\label{tab:CumulativeBaselineRecovery}
\begin{tabular}{@{}l S[table-format=1.3] S[table-format=-1.3] @{\,} l *{3}{S[table-format=1.3]} S[table-format=2.1] @{\,} l@{}}
\toprule
\textbf{Parameter} & \multicolumn{1}{l}{\textbf{Truth}} & \multicolumn{2}{l}{\textbf{Bias (MCSE)}} & \multicolumn{1}{l}{\textbf{RMSE}} & \multicolumn{1}{l}{\textbf{Emp. SD}} & \multicolumn{1}{l}{\textbf{Post. SD}} & \multicolumn{2}{l@{}}{\shortstack[l]{\textbf{Coverage, \%}\\\textbf{(MCSE)}}} \\
\midrule
\multicolumn{9}{@{}l}{\textbf{\boldmath$n=200$ and $\alpha=0.5$}}\\*
$\Lambda_0\left(2\right)$ & 1.068 & 0.047 & \mbox{(\tablenum[table-format=1.3]{0.009})} & 0.201 & 0.196 & 0.195 & 96.2 & \mbox{(\tablenum[table-format=1.1]{0.9})} \\
$H_0\left(2\right)$ & 0.124 & -0.002 & \mbox{(\tablenum[table-format=1.3]{0.002})} & 0.039 & 0.039 & 0.040 & 93.8 & \mbox{(\tablenum[table-format=1.1]{1.1})} \\
$\Lambda_0\left(4.5\right)$ & 2.627 & 0.116 & \mbox{(\tablenum[table-format=1.3]{0.022})} & 0.504 & 0.491 & 0.476 & 95.2 & \mbox{(\tablenum[table-format=1.1]{1.0})} \\
$H_0\left(4.5\right)$ & 0.326 & 0.002 & \mbox{(\tablenum[table-format=1.3]{0.004})} & 0.094 & 0.094 & 0.097 & 95.2 & \mbox{(\tablenum[table-format=1.1]{1.0})} \\
\addlinespace[4pt]
\multicolumn{9}{@{}l}{\textbf{\boldmath$n=200$ and $\alpha=0.9$}}\\*
$\Lambda_0\left(2\right)$ & 1.068 & 0.047 & \mbox{(\tablenum[table-format=1.3]{0.009})} & 0.208 & 0.203 & 0.197 & 93.8 & \mbox{(\tablenum[table-format=1.1]{1.1})} \\
$H_0\left(2\right)$ & 0.124 & -0.002 & \mbox{(\tablenum[table-format=1.3]{0.002})} & 0.042 & 0.042 & 0.043 & 93.6 & \mbox{(\tablenum[table-format=1.1]{1.1})} \\
$\Lambda_0\left(4.5\right)$ & 2.627 & 0.132 & \mbox{(\tablenum[table-format=1.3]{0.023})} & 0.520 & 0.504 & 0.484 & 93.2 & \mbox{(\tablenum[table-format=1.1]{1.1})} \\
$H_0\left(4.5\right)$ & 0.326 & 0.008 & \mbox{(\tablenum[table-format=1.3]{0.005})} & 0.108 & 0.108 & 0.107 & 93.4 & \mbox{(\tablenum[table-format=1.1]{1.1})} \\
\addlinespace[4pt]
\multicolumn{9}{@{}l}{\textbf{\boldmath$n=300$ and $\alpha=0.5$}}\\*
$\Lambda_0\left(2\right)$ & 1.068 & 0.025 & \mbox{(\tablenum[table-format=1.3]{0.007})} & 0.165 & 0.163 & 0.157 & 94.6 & \mbox{(\tablenum[table-format=1.1]{1.0})} \\
$H_0\left(2\right)$ & 0.124 & 0.002 & \mbox{(\tablenum[table-format=1.3]{0.002})} & 0.034 & 0.034 & 0.033 & 94.6 & \mbox{(\tablenum[table-format=1.1]{1.0})} \\
$\Lambda_0\left(4.5\right)$ & 2.627 & 0.055 & \mbox{(\tablenum[table-format=1.3]{0.018})} & 0.398 & 0.395 & 0.382 & 94.2 & \mbox{(\tablenum[table-format=1.1]{1.0})} \\
$H_0\left(4.5\right)$ & 0.326 & 0.007 & \mbox{(\tablenum[table-format=1.3]{0.004})} & 0.080 & 0.080 & 0.079 & 94.0 & \mbox{(\tablenum[table-format=1.1]{1.1})} \\
\addlinespace[4pt]
\multicolumn{9}{@{}l}{\textbf{\boldmath$n=300$ and $\alpha=0.9$}}\\*
$\Lambda_0\left(2\right)$ & 1.068 & 0.027 & \mbox{(\tablenum[table-format=1.3]{0.007})} & 0.161 & 0.159 & 0.159 & 93.8 & \mbox{(\tablenum[table-format=1.1]{1.1})} \\
$H_0\left(2\right)$ & 0.124 & -0.001 & \mbox{(\tablenum[table-format=1.3]{0.002})} & 0.035 & 0.035 & 0.035 & 94.4 & \mbox{(\tablenum[table-format=1.1]{1.0})} \\
$\Lambda_0\left(4.5\right)$ & 2.627 & 0.075 & \mbox{(\tablenum[table-format=1.3]{0.017})} & 0.382 & 0.375 & 0.389 & 95.0 & \mbox{(\tablenum[table-format=1.1]{1.0})} \\
$H_0\left(4.5\right)$ & 0.326 & 0.006 & \mbox{(\tablenum[table-format=1.3]{0.004})} & 0.086 & 0.086 & 0.086 & 94.8 & \mbox{(\tablenum[table-format=1.1]{1.0})} \\
\bottomrule
\end{tabular}
\par\vspace{4pt}
\noindent\begin{minipage}{\linewidth}\footnotesize\justifying\noindent\textit{Notes:} Bias and RMSE use posterior means. Emp. SD is the empirical standard deviation of those means; Post. SD is the average posterior standard deviation. Coverage is the percentage of 95\% credible intervals containing the generating value. Parentheses contain Monte Carlo standard errors (MCSEs), in percentage points for coverage. Cumulative baselines are evaluated at zero log frailty and reference covariate values. Their intervals use all retained joint draws.
\end{minipage}
\endgroup
\end{table}

\subsection{Study 2: population targets and completion summaries}
\label{supp:simulation-completion}

\supptabref{tab:CompletionTargets} reports the population means and treatment contrasts used to calculate bias and coverage in \maintabref{tab:CompletionPerformance}. The reference means are identical across rules because borrowing alters only the active treatment contributions. Targets integrate over the observation pattern as well as participant heterogeneity and event outcomes; they are not averages of the observed contrasts in the simulated trials.

Averaged across simulations, approximately 45--47\% of participants in each arm were censored alive before the horizon. Across arms and completion rules, imputation supplied approximately 28--35\% of completed recurrent events and added an average of 8--11 deaths per 100 participants. Switching both components increased the imputed recurrent counts and deaths in the active arm relative to continuation under assigned treatment, while reference arm completions were unchanged.

\begin{table}[!htbp]
\begingroup
\centering
\small
\setlength{\tabcolsep}{4pt}
\renewcommand{\arraystretch}{1.12}
\captionsetup{justification=justified,singlelinecheck=false,font=small}
\caption{Population targets under the generating completion rules.}
\label{tab:CompletionTargets}
\begin{tabular}{@{}ll S[table-format=1.3] S[table-format=1.3] S[table-format=-1.3]@{}}
\toprule
\textbf{Rule} & \textbf{Outcome} & \multicolumn{1}{l}{\textbf{Reference}} & \multicolumn{1}{l}{\textbf{Active}} & \multicolumn{1}{l@{}}{\textbf{Difference}} \\
\midrule
MAR & Recurrent count & 3.509 & 2.879 & -0.630 \\
MAR & Death risk & 0.350 & 0.265 & -0.085 \\
MAR & Restricted mean survival & 3.706 & 3.916 & 0.209 \\
Both switch & Recurrent count & 3.509 & 3.085 & -0.424 \\
Both switch & Death risk & 0.350 & 0.293 & -0.057 \\
Both switch & Restricted mean survival & 3.706 & 3.868 & 0.162 \\
\bottomrule
\end{tabular}
\par\vspace{4pt}
\begin{minipage}{\linewidth}
\footnotesize\justifying\noindent\textit{Notes:} MAR retains both treatment effects after censoring; both switch removes both effects. Targets average over frailty, the baseline covariate, and the potential censoring time. Differences are active minus reference. Death risk is a probability and restricted mean survival is measured in years.
\end{minipage}
\endgroup
\end{table}

\section{Further completion variance calculations}
\label{supp:completion-details}

Using the notation and conditioning conventions of \appref{app:completion}, the following calculations distinguish integration over recurrent counts from integration over both recurrence and survival. Missing moments are zero for $I_i=0$, without evaluating survival after an observed death.

Conditional on $\mathcal G_M$ and all sampled terminal endpoints, integrating only the Poisson counts removes variance $M^{-2}\sum_m\sum_i w_i^2\Lambda_{i,\mathrm{mis}}^{\omega_R}\left(T_i^{\omega_D,\left(m\right)}, \Theta^{\left(m\right)}\right)$. Integrating terminal endpoints as well removes the additional exposure variation in \eqref{eq:mixedpoissonvariance}. The implementation retains both summaries and uses full integration as the diagnostic for the point estimate.

The second moment of the random integrated intensity is
\begin{equation}
\E\left\{\Lambda_{i,\mathrm{mis}}^{\omega_R}\left(T_i^{\omega_D}, \Theta\right)^2\middle| \Data, \Theta\right\}
=2I_i\int_{C_i}^{\tau}\lambda_i^{R, \omega_R}\left(t\middle| \Theta\right)
S_i^{\omega_D}\left(t\middle| C_i, \Theta\right)
\left\{\int_{C_i}^{t}\lambda_i^{R, \omega_R}\left(u\middle| \Theta\right)\,\mathrm du\right\}\,\mathrm dt.
\label{eq:secondmoment}
\end{equation}
Expanding the squared integral and using survival to the later of its two times gives this identity; the diagonal has measure zero. Subtracting $\left\{\mu_{i,\mathrm{mis}}^{\bm\omega}\left(\Theta\right)\right\}^2$ gives the exposure variance in \eqref{eq:mixedpoissonvariance}.

\FloatBarrier
\end{document}